\documentclass[11pt]{article}
\usepackage[margin=1in]{geometry}
\usepackage{amsmath,amssymb,amsthm,bm}
\usepackage{graphicx}
\usepackage{subcaption}
\usepackage[round]{natbib}
\usepackage{xcolor}
\usepackage[hidelinks]{hyperref}
\usepackage{setspace}
\newtheorem{proposition}{Proposition}
\newcommand{\pkg}[1]{\textbf{#1}}

\title{Bayesian Time-to-event Density Regression with Application to High Dimensional Data}
\author{Arnab Kumar Maity$^{1}$, Debdeep Pati$^{2}$, Indrajit Ghosh$^{3}$ and Bani K. Mallick$^{4}$\\[1ex]
{\small $^{1}$Global Biostatistics \& Data Sciences, Boehringer Ingelheim, CT, USA}\\
{\small $^{2}$Dept of Mathematics \& Statistics, Boston University, Boston, MA, USA}\\
{\small $^{3}$Global Statistical Sciences, Eli Lilly and Company, Indianapolis, IN, USA}\\
{\small $^{4}$Department of Statistics, Texas A\&M University, College Station, TX, USA}\\[1ex]
{\small \texttt{Arnab.Maity@boehringer-ingelheim.com}, \texttt{debdeep@bu.edu},}\\
{\small \texttt{ghosh\_indrajit@lilly.com}, \texttt{bmallick@stat.tamu.edu}}}
\date{}

\begin{document}
\maketitle

\begin{abstract}
Selecting genes associated with survival from high-throughput expression data usually relies on a parametric model for the event times, and can fail when that model is wrong. We propose a Bayesian linear transformation model for right-censored survival times in which an unknown monotone transformation of the log time follows a Gaussian linear regression. The transformation has a Gaussian process prior constrained to be nondecreasing; an affine transformation gives the log-normal accelerated failure time model. The predictors shift the location of the response on the transformed scale, not its scale or shape. A horseshoe prior on the coefficients allows more predictors than subjects, and censored times are imputed by data augmentation. In simulations with non-normal log event times, the model selected exactly the data-generating predictors in at least 94 of 100 replicates in every setting, against 19 to 83 for a log-normal model with the same prior at the smaller sample size, and predicted held-out observations better throughout. In glioblastoma data from The Cancer Genome Atlas, with 48 and 17,814 genes, it had a smaller DIC and WAIC than the log-normal model, but no coefficient had a 95\% credible interval excluding zero, and the two predicted held-out survival about equally well.

\end{abstract}

\section{Introduction}  \label{sec:intro}

Conditional density estimation models the distribution of a response given a set of covariates. Methods for estimating a conditional density are either parametric or nonparametric. In studies that relate gene expression to survival, the number of genes usually exceeds the number of patients, and the genes are selected under a model for the survival times.

Conditional density estimation with many covariates has been studied for uncensored responses \citep{izbicki2016nonparametric, shen2016adaptive}. For censored survival times, variables can be selected without a parametric model for the response through penalized and Bayesian versions of the proportional hazards model and through penalized transformation and accelerated failure time (AFT) models; these are reviewed below. The question matters most for high-throughput data sets, in which the number of gene or protein expressions often exceeds the number of subjects. If such data violate a parametric assumption, normality for example, a selection procedure built on that assumption can miss the relevant variables. This article considers a Bayesian linear transformation model for time-to-event data in which the number of predictors can exceed the sample size.

Parametric approaches assume a specific functional form for the conditional density. They are efficient when the form is correct and can fail when it is not. Nonparametric methods avoid assumptions on the shape of the distribution and are therefore useful when little is known about it. Kernel estimators are the best known of them; for conditional densities, \cite{hall2004cross} choose the smoothing parameters of a kernel estimator by cross-validation. Mixtures of experts, in which the weights of a mixture of regressions depend on the covariates, are an alternative \citep{villani2009regression}.

Bayesian nonparametric methods for conditional densities fall into two groups. The first models the joint distribution of the response and the covariates by a Dirichlet process mixture and obtains the conditional density of the response from it \citep{muller1996bayesian}; \cite{wade2014improving} show that the predictions of such joint models deteriorate as the number of covariates increases, and propose a modification. The second places a prior directly on the collection of conditional distributions indexed by the covariates, using the dependent nonparametric processes of \cite{maceachern2001decision} and related constructions \citep{dunson2007bayesian}. In this second group, \cite{de2009bayesian} model right-censored survival times, with a small number of covariates. Logistic Gaussian processes were extended to density regression by \cite{tokdar2010bayesian}; \cite{kim2026finite} give a finite-rank version in which the normalizing constant of the density is available in closed form.

Some of these methods reduce the dimension of the covariates or select among them: the cross-validation of \cite{hall2004cross} smooths out irrelevant covariates, \cite{villani2009regression} use a variable selection prior in each mixture component, and \cite{tokdar2010bayesian} project the covariates onto a subspace. Variable selection is the main task in the analysis of high-throughput genomic, transcriptomic or proteomic data, where the number of covariates is close to or larger than the number of observations. \cite{efromovich2010dimension} combined dimension reduction with density regression, and \cite{izbicki2016nonparametric} proposed a series estimator for a large number of covariates of low intrinsic dimension. Bayesian treatments are due to \cite{chung2009nonparametric} and \cite{shen2016adaptive}. The former introduced a probit stick-breaking process (PSBP) as a prior for an uncountable collection of predictor-dependent random distributions and modeled the conditional distributions by a PSBP mixture of normal regressions; the latter placed a B-spline prior on the space of conditional densities, with a variable selection component, and obtained posterior contraction rates when the number of covariates grows with the sample size. The model of \cite{chung2009nonparametric} lets the shape of the conditional distribution change with the predictors and is in that respect more flexible than the model proposed here. It was developed for uncensored responses and illustrated with up to 20 candidate predictors; censored responses could in principle be imputed within its sampler by data augmentation, but we do not know of an implementation.

The model of this paper is a linear transformation model, in which an unknown monotone transformation of the survival time is linearly related to the covariates and the distribution of the error is specified; the proportional hazards and proportional odds models belong to this class \citep{cheng1995analysis}. \cite{hothorn2018most} parameterize the transformation by a monotone basis expansion and estimate it by maximum likelihood, with exact likelihood contributions under random censoring. With many covariates and right-censored data, variables have been selected in linear transformation models with an unknown transformation by penalized estimating equations \citep{zhang2010sparse} and by elastic-net penalized likelihood \citep{kook2021regularized}. In the semiparametric AFT model the transformation is the logarithm and the error distribution is left unspecified; \cite{suder2022scalable} compute penalized rank-based estimators for it when $ p $ is much larger than $ n $.

Among Bayesian approaches, \cite{zhou2018unified} fit proportional hazards, proportional odds and AFT models with a Bernstein polynomial baseline to arbitrarily censored data, with spike-and-slab variable selection, and \cite{carlan2024bayesian} give a Bayesian formulation of conditional transformation models with monotone spline bases and smoothness priors, including censored responses; neither treats more covariates than observations. \cite{kowal2025monte} consider a Gaussian regression for an unknown monotone transformation of an uncensored response and infer the transformation from the marginal distributions of the response and the covariates, without a prior on it. For right-censored data with $ p $ larger than $ n $, Bayesian variable selection and shrinkage have been developed for the log-normal AFT model, in which the transformation is fixed \citep{sha2006bayesian, maity2020bayesian}, and under proportional hazards \citep{nikooienejad2020bayesian}. The model proposed here combines an unknown transformation, as in the first group, with a shrinkage prior for $ p $ larger than $ n $, as in the second. We are not aware of an earlier Bayesian treatment that does both for right-censored data.

We place the Gaussian process prior on the transformation $ G $ and constrain it to be monotone, using the finite-dimensional Gaussian process emulator of \cite{maatouk2017gaussian}. Gaussian processes under monotonicity constraints have been studied before, for example by \cite{riihimaki2010gaussian}. The finite-dimensional constrained Gaussian process of \cite{maatouk2017gaussian} was used for monotone and convex regression by \cite{ray2020efficient}, who sample the constrained coefficients by elliptical slice sampling after a smooth relaxation of the constraint, and \cite{lin2014bayesian} obtain monotone estimates by projecting Gaussian process draws onto the space of monotone functions; neither treats censored responses or a transformation model.

For the coefficients of the predictors we use a global-local shrinkage prior. Such priors shrink all coefficients through a global scale while local scales allow the large ones to escape. We adopt the horseshoe prior of \cite{carvalho2010horseshoe}, which has strong theoretical properties in the normal means problem \citep{van2017adaptive}.

Our contribution is the following. First, we model the log survival time by a linear transformation model, in which an unknown monotone transformation of the response follows a Gaussian linear regression. At a fixed value of the covariates, a suitable monotone transformation can represent any continuous distribution with a positive density. Across values of the covariates the model allows only a shift of location on the transformed scale, so it does not represent heteroscedasticity or a shape that changes with the covariates. The formulation is similar in spirit to the most likely transformation of \cite{hothorn2018most}. Second, we build a Bayesian hierarchical model with a Gaussian process prior on the transformation and a horseshoe prior on the regression coefficients. Third, we give a Markov chain Monte Carlo (MCMC) sampler in which the censored observations are imputed by data augmentation \citep{tanner1987calculation} and which runs with many more predictors than subjects. We compare the model with the log-normal AFT model under the same prior, in simulations and in two glioblastoma data sets.

Section \ref{section_methodology} describes the hierarchical model. The simulations in Section \ref{section_simulation} compare its variable selection and prediction accuracy with those of the log-normal AFT model. Section \ref{section_tcga} applies the method to high-throughput gene expression data on glioblastoma patients from the publicly available consortium The Cancer Genome Atlas (TCGA), and Section \ref{section_conclusion} concludes.

\section{Bayesian Survival Density Regression}  \label{section_methodology}

\subsection{Preliminaries}

For subject $ i = 1, \ldots, n $, let $ t_i $ be the event time and $ c_i $ the censoring time, both on the original time scale, and let $ x_i = (x_{1i}, \ldots, x_{pi})^{\rm T} $ be the covariates. We observe $ t_i^* = \min(t_i, c_i) $ and the indicator $ \delta_i = I(t_i \le c_i) $, so censoring is applied on the original time scale. Throughout, $ y_i = \log t_i $ is the log event time and $ y_i^* = \log t_i^* $ is the log observed time; $ y_i^* = y_i $ when $ \delta_i = 1 $. The model is written for $ y_i $. The stochastic relationship between the response and the covariate matrix $ X $ is described by the conditional density $ f(y|X, \beta) $ of the log event time. For survival data an accelerated failure time model is often used, in which the response is log transformed; assuming normality on the log scale gives the log-normal AFT regression. In many applications the normality assumption is violated, and $ f(y|X, \beta) $ must then be estimated. We do this nonparametrically.

\subsection{Conditional Density Estimation}

We assume that a function $ G(\cdot) $ of the response $ y_i $ follows a Normal distribution with mean $ x_i^{\rm T} \beta $ and variance $ \sigma^2 $, that is, $ G(y_i) \sim \mathcal{N}(x_i^{\rm T} \beta, \sigma^2) $ for $ i = 1, \ldots, n $, where $ y_i $ is the log event time of Section 2.1. The log-normal AFT model is the special case in which $ G $ is affine, $ G(y) = a + b y $ with $ b > 0 $. Assuming that $ G: \mathbb{R} \rightarrow \mathbb{R} $ is monotone increasing and differentiable, we propose the following transformation model for the log event time $ y_i $, written here with $ \sigma = 1 $ (see Section 2.4),
\[
f(y_i \mid x_i) = \phi(G(y_i) - x_i^{\rm T} \beta) G'(y_i),
\]
where $ \phi $ is the density of the standard Normal distribution and $ G'(\cdot) $ is the first derivative of $ G(\cdot) $. The covariates enter only through the location $ x_i^{\rm T} \beta $ on the transformed scale, so this is a linear transformation model: the conditional distributions at two covariate values differ by a shift on the scale of $ G $, and the model does not represent heteroscedasticity or a shape that changes with the covariates. Introducing a latent variable through a Gaussian process is a popular way to build flexible models for densities \citep{kundu2014latent, pati2011posterior}. Without a constraint the latent function is not identifiable. We impose monotonicity so that the latent function and the parameter $ \beta $ are identified.

We place priors on the function $ G(.) $ and on the regression coefficient $ \beta $. For $ G(.) $ we use a Gaussian process (GP) prior; \cite{kundu2014latent}, by contrast, assigned a Gaussian process prior to a transfer function from a uniform latent variable to the response, which plays the role of $ G^{-1} $. Priors for $ \beta $ are well studied in both low and high dimensions. A normal prior is adequate when $ p $ is much smaller than $ n$, and when $ p $ is large one can use a global-local shrinkage prior such as the normal-gamma \citep{griffin2010inference} or the horseshoe \citep{carvalho2010horseshoe}. We use the horseshoe, which shrinks noise variables strongly; see, for example, \cite{van2017adaptive}. We refer to the resulting model as the monotone Gaussian process transformation model (mGPT) for survival density regression. 

\subsection{Gaussian Process Emulator with Monotonicity}\label{arx_sec_gp}

We specify a Gaussian process prior on the function $ G (. ) $ with mean $ 0 $ and covariance function $\hbox{$  K: (u, v) \in \mathbb{R} \times \mathbb{R} \rightarrow K(u, v) \in \mathbb{R} $} $, also called a kernel; popular choices are the Gaussian and the Mat\'ern kernels. To impose monotonicity we follow \cite{maatouk2017gaussian} and first place $ N + 1 $ knot points on the data space, $ u_0 < u_1 < \ldots < u_N $, such that $ u_0 \le \min(y_1^*, \ldots, y_n^*) $ and $ u_N \ge \max(y_1^*, \ldots, y_n^*) $. The knots are fixed before the model is fitted and are equally spaced over the full range of the data, i.e. $ u_j = u_0 + j \Delta_N $, $ j = 0, \ldots, N $, $ \Delta_N = (u_N - u_0)/N $. We use 60 knots ($ N = 59 $), with $ u_0 $ placed below the smallest observed log time and $ u_N $ above the largest, each by 10\% of the range of the observed log times. All results reported here use the Mat\'ern kernel with smoothness $ 3/2 $,
\[
K(u, v) = \sigma_K^2 \left( 1 + \frac{\sqrt{3}\, |u - v|}{\ell} \right) \exp\left( - \frac{\sqrt{3}\, |u - v|}{\ell} \right),
\]
with length-scale $ \ell = (u_N - u_0)/4 $. The standard deviation is $ \sigma_K = c\, \ell / \{\sqrt{3}\, (u_N - u_0)\} $, so that the prior standard deviation of the derivative $ G' $ before the constraint is imposed, $ \sqrt{3}\, \sigma_K / \ell $, equals $ c / (u_N - u_0) $; the scale $ c $ is given the prior $ \log c \sim \mbox{N}(\log 12, 0.6^2) $ and is updated with the other parameters.

\begin{figure}[h]
	\centering
	\begin{subfigure}[t]{0.45\textwidth}
		\caption{}
		\includegraphics[width=\linewidth]{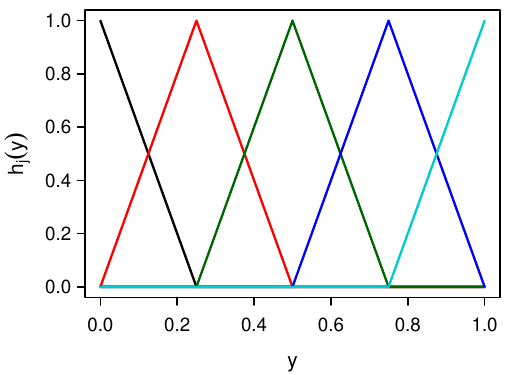}
		\label{figure_basis1a}
	\end{subfigure}
	\begin{subfigure}[t]{0.45\textwidth}
		\caption{}
		\includegraphics[width=\linewidth]{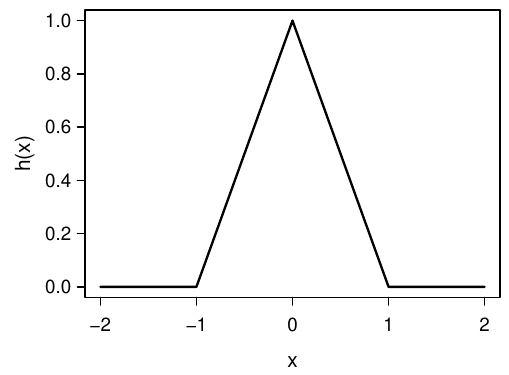}
		\label{figure_basis1b}
	\end{subfigure}
	\begin{subfigure}[t]{0.45\textwidth}
		\caption{}
		\includegraphics[width=\linewidth]{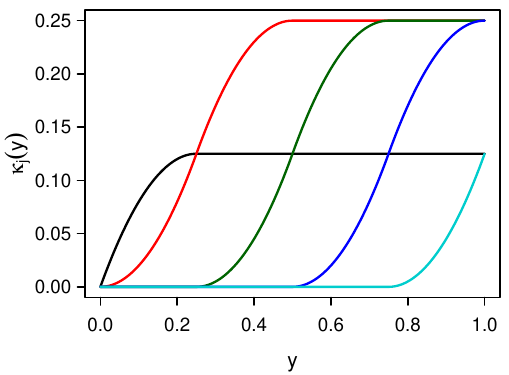}
		\label{figure_basis2a}
	\end{subfigure}
	\begin{subfigure}[t]{0.45\textwidth}
		\caption{}
		\includegraphics[width=\linewidth]{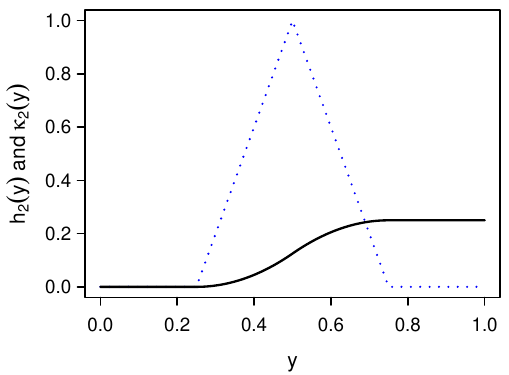}
		\label{figure_basis2b}
	\end{subfigure}
	\caption{The basis for $ N = 4 $, $ u_0 = 0 $ and $ u_N = 1 $. (a) The functions $ h_j(y) $, $ j = 0, \ldots, N $. (b) The function $ h(x) $. (c) The basis functions $ \kappa_j(y) $, $ j = 0, \ldots, N $. (d) The function $ h_2(y) $ (blue, dotted) with $ \kappa_2(y) $ (black, solid).}
\end{figure}

As in \cite{maatouk2017gaussian}, the basis functions are $ h_j(y) = h((y - u_j)/\Delta_N), \quad j = 0, \ldots, N $, where $ \hbox{$ h(x) = (1 - |x|)I(|x| \le 1) $} $. Figures \ref{figure_basis1a} and \ref{figure_basis1b} show $ h_j(.), \quad j = 0, \ldots, N $ and $ h(.) $ for $ N = 4 $, $ u_0 = 0 $, and $ u_N = 1 $. 

Monotonicity is imposed by approximating the function as 
\begin{equation}  \label{equation_GP}
G(y_i) \approx G^{N}(y_i) = \zeta + \sum_{j = 0}^N \xi_j \kappa_j(y_i),
\end{equation}  
where $ \zeta = G(u_0) $ and $ \xi_j = G'(u_j), \quad j = 0, \ldots, N $; and $ \kappa_j(y) = \int_{u_0}^{y} h_j(t) dt, \quad y \in [u_0, u_N] $. Outside $ [u_0, u_N] $, $ G^N $ is continued linearly, with slope $ \xi_0 $ below $ u_0 $ and $ \xi_N $ above $ u_N $, so that it is nondecreasing on the real line when every $ \xi_j \ge 0 $. Under the prior of Section 2.4 every $ \xi_j $ is positive with probability one, so that $ G^N $ is strictly increasing and its inverse is defined everywhere. Figures \ref{figure_basis2a} and \ref{figure_basis2b} display the basis functions $ \kappa_j(.) $ for $ N = 4 $, $ u_0 = 0 $ and $ u_N = 1 $. We assume that $ (\zeta, \bm{\xi}^{\rm T})^{\rm T} $, with $ \bm{\xi} = (\xi_0, \ldots, \xi_N)^{\rm T} $, follows a zero-mean Gaussian distribution with covariance matrix
\[
\Sigma^N = \begin{bmatrix}
K(u_0, u_0) & \frac{\partial}{\partial y'} K(u_0, u_j) \\
\frac{\partial}{\partial y} K(u_i, u_0) & \Sigma_{ij}^N \\
\end{bmatrix}
\]
with $ \hbox{$ \Sigma_{ij}^N = \frac{\partial^2}{\partial y \partial y'} K(u_i, u_j), \quad i, j = 0, \ldots, N $} $.

The following properties are Proposition 2 of \cite{maatouk2017gaussian}, who state them on the interval $ [0, 1] $; they carry over to $ [u_0, u_N] $ by an affine change of variable.

\begin{proposition}[\citealp{maatouk2017gaussian}, Proposition 2]  \label{theorem_GP}
	Suppose that the sample paths of the Gaussian process $ G $ with covariance function $ K $ are almost surely continuously differentiable on $ [u_0, u_N] $. Then
	\begin{itemize}
		\item $ G^N(.) $ is a Gaussian process with covariance function $ K_N(y, y') = (1, \bm{\kappa}(y)^{\rm T}) \, \Sigma^N \, (1, \bm{\kappa}(y')^{\rm T})^{\rm T} $, where $ \bm{\kappa}(y) = (\kappa_0(y), \ldots, \kappa_N(y))^{\rm T} $.

		\item $ G^N(.) $ converges uniformly to $ G(.) $ on $ [u_0, u_N] $ with probability 1 as $ N \rightarrow \infty $.

		\item $ G^N(.) $ is nondecreasing if and only if $ \xi_j \ge 0, \quad j = 0, \ldots, N $.
	\end{itemize}
\end{proposition}

By the third part of Proposition \ref{theorem_GP}, the monotonicity of $ G^N $ is equivalent to $ N + 1 $ linear constraints on its coefficients. The MCMC samples are therefore generated from a posterior in which $ \xi_0, \ldots, \xi_N $ are restricted to be nonnegative and $ \zeta $ is unrestricted.

\subsection{Model Specification}\label{arx_sec_model}

With the notation of Section 2.1, the observed data are $ (y_i^*, \delta_i, x_i) $, $ i = 1, \ldots, n $, with $ \delta_i = 1 $ if the event time is observed and $ \delta_i = 0 $ if it is censored. We assume that the censoring times are independent of the event times given the covariates. With $ \sigma^2 $ fixed we may assume, without loss of generality, that $ G(y_i) \sim N(x_i^{\rm T} \beta, 1) $, so that the likelihood of the observed data is
\begin{align*}
	g(y^*, \delta) = & \prod_{i = 1}^{n} [f(y_i^* \mid x_i)]^{\delta_i} [\{1 - F(y_i^* \mid x_i)\}]^{1 - \delta_i}  \\
	= & \prod_{i = 1}^{n} \{\phi(G^{N}(y_i^*) - \bm{x}_i^{\rm T} \bm{\beta}) \, (G^{N})'(y_i^*)\}^{\delta_i} \{1 - \Phi(G^{N}(y_i^*) - \bm{x}_i^{\rm T} \bm{\beta})\}^{(1 - \delta_i)},
\end{align*}
where $ F $ is the distribution function with density $ f $. An observed event contributes the density, which includes the derivative of $ G^N $, and a censored observation contributes the survival probability alone. Here $ (G^{N})'(y) = \sum_{j = 0}^{N} \xi_j h_j(y) $ is the first derivative of $ G^N(y) $; the vector of its values at the observations is $ H \bm{\xi} $, with $ H_{ij} = h_j(y_i^*) $.

The prior specification is
\begin{align*}
	(\zeta, \bm{\xi}^{\rm T})^{\rm T} & \sim \mbox{N}(0, \Sigma^N) I(\xi_j \ge 0), \quad j = 0, \ldots, N  \\
	\beta_j & \sim \mbox{N}(0, \lambda_j^2 \tau^2)  \\
	\lambda_j & \sim \mbox{C}^{+} (0, 1)  \\
	\tau    & \sim \mbox{C}^{+} (0, 1)   
\end{align*}
where $ \mbox{C}^{+}(0, 1) $ is the standard half-Cauchy distribution, with density $ f(x) = 2/\{\pi (1 + x^2)\} $ for $ x > 0 $. The $ \lambda_j $'s control the shrinkage of individual coefficients, while $ \tau $ controls global shrinkage and so borrows strength across the predictors. The horseshoe prior has been found useful for survival data \citep{maity2020bayesian}.

\subsection{Variable Selection and Posterior Inference}\label{arx_sec_inference}

The posterior distribution is not available in closed form. We sample from it by MCMC with data augmentation for the censored observations. The sampler combines exact Gibbs updates with elliptical slice sampling for the coefficients of the transformation and slice sampling for the shrinkage parameters; it is described in Supplementary Section~\ref{section_appendix_posterior} and is used for all results reported here.

Variable selection requires further processing of the posterior sample. One suggestion is to use the posterior credible intervals of the coefficients, and for the horseshoe prior \cite{carvalho2010horseshoe} suggested setting to zero the coefficients for which $ E\left(\frac{1}{1 + \lambda^2}|W \right) > 0.5 $. Each of these rules needs a threshold or a credible level, and \cite{li2017variable} noted that selection by thresholding is sensitive to the threshold chosen. \cite{hahn2015decoupling} gave a decision-theoretic justification for a posterior summary, but it is not yet available for censored data.

Under sparsity, the posterior estimates of the coefficients obtained with a good shrinkage prior should fall into two clusters, the larger of them centered near zero. \cite{li2017variable} proposed a selection rule based on 2-means clustering of the absolute values of the coefficients, which needs no threshold. We use a simplified form of their rule: we apply 2-means clustering, with 10 random starts, to the absolute values of the posterior means of the regression coefficients and select the variables in the cluster with the larger centre, which under sparsity is the smaller cluster. Like the rules above, this is a summary of the marginal posterior distributions and gives no measure of the uncertainty of the selection; and because it always forms two clusters, it selects at least one variable.

For Table \ref{table_simulation}, each model was fitted to each simulated data set with three chains started from random values, with 5,000 burn-in iterations followed by 50,000 iterations. The fits to the two glioblastoma data sets used the same number of chains and iterations, except those to all 352 patients of the data with 17,814 genes, which had 200,000 iterations. Convergence was assessed with the rank-normalized split-$ \hat{R} $ and the bulk effective sample size (ESS) of \cite{vehtari2021rank}, computed from the three chains for every $ \beta_j $, for $ G $ at the 5\%, 25\%, 50\%, 75\% and 95\% quantiles of the observed log times $ y_i^* $, and for the total log-likelihood. A fit met the criterion if $ \hat{R} \le 1.01 $ and the bulk ESS was at least 400 for all of these quantities. The criterion was met by 1,396 of the 1,600 mGPT fits (87\%) and by 1,577 of the 1,600 AFT fits (99\%) of Table \ref{table_simulation}, and no fit had an $ \hat{R} $ above 1.05. Table \ref{table_simulation} uses all fits; it is recomputed from the fits that met the criterion in Supplementary Table~\ref{table_s_pass}. For the data with 48 genes the criterion was met by both models on the full data and in each of the 10 training sets, and for the data with 17,814 genes by both models on the full data. The fits to the 20 training sets of that data set met it in 5 cases for mGPT and in 7 for the AFT model; in each of the others between one and three of the 17,814 coefficients were flagged. Starting values, thinning, the diagnostics by setting and the computing times are given in Supplementary Section~\ref{section_appendix_table1}.

\section{Simulation Study}  \label{section_simulation}

We conduct simulation studies to compare the proposed model with the log-normal AFT model when the normality assumption is violated. In each data set the covariates $ x_i $, $ i = 1, \ldots, n $, are independent standard normal vectors of length $ p = 200 $ or $ 1000 $, and $ n = 100 $ or $ 200 $. The first five elements of $ \beta $ are $ 1 $ or $ -1 $, with the signs drawn at random for each data set, and the remaining elements are $ 0 $. The log event times are $ y_i = G^{-1}(x_i^{\rm T} \beta + \varepsilon_i) $, with independent $ \varepsilon_i \sim \mbox{N}(0, 1) $, so that $ G(y_i) \sim \mbox{N}(x_i^{\rm T} \beta, 1) $. As increasing functions we take the polynomials $ G(y) = a y^m + b $, $ m = 3, 5 $, with $ a = 1 $ and $ b = 1 $. Because these functions are not affine, the log event times $ y_i $ generated in this way are not normally distributed, and the log-normal AFT model is misspecified. The case in which $ G $ is the identity map, so that the log-normal AFT model is correct, is reported in Supplementary Section~\ref{section_appendix_lognormal}.

The event times are $ t_i = \exp(y_i) $. The censoring times are log-normal, $ \log c_i \sim \mbox{N}(\mu_c, 1) $, independent of the event times and of the covariates, and the observed time is $ t_i^* = \min(t_i, c_i) $, so that censoring is applied on the original time scale. For each $ G $, $ \mu_c $ was chosen, by Monte Carlo, so that the probability of censoring in the simulated population is 20\% or 35\%; the censoring rates in the training sets, averaged over the replicates, are given in Table \ref{table_simulation}. For each data set an independent test set of 1,000 subjects is generated in the same way. Each of the 16 settings is replicated 100 times, and Table \ref{table_simulation} reports averages over the replicates; their Monte Carlo standard errors are in Supplementary Table~\ref{table_s_se}.

The comparator is the Bayesian log-normal AFT model with a horseshoe prior on the coefficients. It is the special case of the model of Section 2 in which the transformation is restricted to be affine, $ G(y) = \zeta + b (y - u_0) $ with $ b > 0 $, and it is fitted with the same priors, the same imputation of the censored times and the same sampler as mGPT (Section 2.5 and Supplementary Section~\ref{section_appendix_posterior}).

\begin{figure}[h]
	\centering
	\begin{subfigure}[t]{0.45\textwidth}
		\caption{}
		\includegraphics[height = 5cm, width = 7cm]{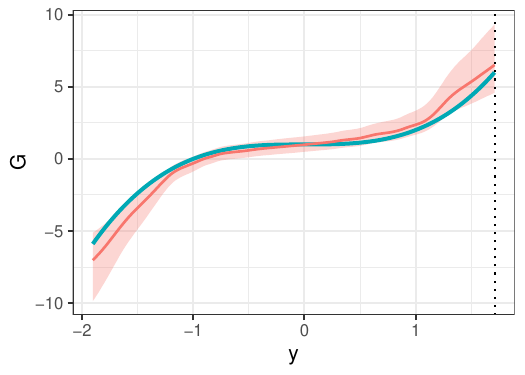}
		\label{figure_Ghat3}
	\end{subfigure}
	\begin{subfigure}[t]{0.45\textwidth}
		\caption{}
		\includegraphics[height = 5cm, width = 7cm]{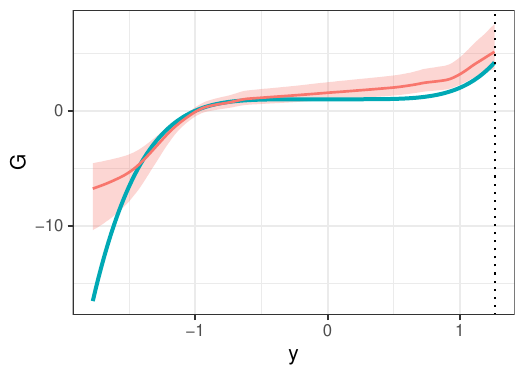}
		\label{figure_Ghat5}
	\end{subfigure}
	\caption{The posterior mean of $ G $ (red), with its pointwise 95\% credible band (shaded), and the true $ G $ (blue-green), for (a) $ G(y) = y^3 + 1 $ and (b) $ G(y) = y^5 + 1 $, in the first replicate with $ n = 100 $, $ p = 200 $ and 20\% censoring, over the range of the observed log times of the training set. The dotted line marks the largest observed event time.}
\end{figure}

Figures \ref{figure_Ghat3} and \ref{figure_Ghat5} show the mGPT estimate of $ G $ in the first replicate of the settings with $ n = 100 $, $ p = 200 $ and 20\% censoring, for the polynomials of degrees 3 and 5 respectively. For $ G(y) = y^3 + 1 $ the estimate follows the true curve, and its pointwise 95\% credible band misses the true curve only for $ y $ between $ -1.61 $ and $ -1.30 $. For $ G(y) = y^5 + 1 $ the estimate has the shape of the true curve but lies above it over most of the range, and below about $ y = -1.3 $, where 13 of the 100 training observations fall, it is much flatter than the truth; the band misses the true curve at 172 of the 400 points of the grid. Over the 100 replicates of each of these two settings, the band covered the true $ G $ at a median of 76\% and 62\% of the grid points, well below the nominal 95\%.

\begin{table}[!htbp]
	\centering
	\caption{Variable selection and prediction by mGPT and by the log-normal AFT model with the same horseshoe prior, averaged over 100 replicates of each setting; the criteria are defined in the text. Censoring: censoring rate in the training sets, averaged over the replicates. Monte Carlo standard errors are given in Supplementary Table~\ref{table_s_se}. All 100 replicates are included, also those whose fits did not meet the convergence criterion of Section 2.5; convergence diagnostics are given in Supplementary Table~\ref{table_s_diag}, and the table recomputed from the fits that met the criterion in Supplementary Table~\ref{table_s_pass}. \label{table_simulation}}
	\small\addtolength{\tabcolsep}{0.05pt}
	\resizebox{\textwidth}{!}{
		\begin{tabular}{l|ll|ll|ll|ll}
		\hline\hline
		 & \multicolumn{4}{|c}{$ p = 200 $} & \multicolumn{4}{c}{$ p = 1000 $} \\
		 & \multicolumn{2}{c}{$ G(y) = y^3 + 1 $} & \multicolumn{2}{c}{$ G(y) = y^5 + 1 $} & \multicolumn{2}{c}{$ G(y) = y^3 + 1 $} & \multicolumn{2}{c}{$ G(y) = y^5 + 1 $} \\
		 & mGPT & AFT & mGPT & AFT & mGPT & AFT & mGPT & AFT \\
		\hline\hline
		 & \multicolumn{8}{c}{$ n = 100 $} \\
		 & \multicolumn{2}{c}{Censoring 20.3\%} & \multicolumn{2}{c}{Censoring 20.9\%} & \multicolumn{2}{c}{Censoring 19.6\%} & \multicolumn{2}{c}{Censoring 19.9\%} \\
		\hline
		Correct & 98 & 79 & 100 & 62 & 99 & 83 & 98 & 46 \\
		FPR & 0.000 & 0.001 & 0.000 & 0.001 & 0.000 & 0.000 & 0.000 & 0.000 \\
		FNR & 0.002 & 0.034 & 0.000 & 0.068 & 0.000 & 0.032 & 0.006 & 0.144 \\
		DSM & 5.00 & 4.93 & 5.00 & 4.81 & 5.01 & 4.92 & 4.97 & 4.71 \\
		MSPE & 0.341 & 0.451 & 0.321 & 0.459 & 0.320 & 0.431 & 0.310 & 0.490 \\
		IBS & 0.083 & 0.114 & 0.080 & 0.127 & 0.080 & 0.110 & 0.078 & 0.133 \\
		\hline
		 & \multicolumn{2}{c}{Censoring 34.2\%} & \multicolumn{2}{c}{Censoring 35.5\%} & \multicolumn{2}{c}{Censoring 35.4\%} & \multicolumn{2}{c}{Censoring 34.8\%} \\
		\hline
		Correct & 100 & 70 & 99 & 40 & 94 & 63 & 97 & 19 \\
		FPR & 0.000 & 0.000 & 0.000 & 0.001 & 0.000 & 0.000 & 0.000 & 0.000 \\
		FNR & 0.000 & 0.054 & 0.000 & 0.152 & 0.006 & 0.086 & 0.010 & 0.274 \\
		DSM & 5.00 & 4.81 & 5.01 & 4.47 & 5.08 & 4.90 & 4.95 & 4.02 \\
		MSPE & 0.264 & 0.365 & 0.242 & 0.391 & 0.274 & 0.396 & 0.235 & 0.441 \\
		IBS & 0.068 & 0.097 & 0.059 & 0.108 & 0.069 & 0.102 & 0.059 & 0.116 \\
		\hline
		 & \multicolumn{8}{c}{$ n = 200 $} \\
		 & \multicolumn{2}{c}{Censoring 19.8\%} & \multicolumn{2}{c}{Censoring 19.6\%} & \multicolumn{2}{c}{Censoring 20.3\%} & \multicolumn{2}{c}{Censoring 20.1\%} \\
		\hline
		Correct & 100 & 100 & 100 & 100 & 100 & 100 & 100 & 92 \\
		FPR & 0.000 & 0.000 & 0.000 & 0.000 & 0.000 & 0.000 & 0.000 & 0.000 \\
		FNR & 0.000 & 0.000 & 0.000 & 0.000 & 0.000 & 0.000 & 0.000 & 0.002 \\
		DSM & 5.00 & 5.00 & 5.00 & 5.00 & 5.00 & 5.00 & 5.00 & 5.06 \\
		MSPE & 0.316 & 0.389 & 0.301 & 0.391 & 0.325 & 0.398 & 0.309 & 0.393 \\
		IBS & 0.076 & 0.102 & 0.072 & 0.115 & 0.078 & 0.104 & 0.073 & 0.116 \\
		\hline
		 & \multicolumn{2}{c}{Censoring 34.5\%} & \multicolumn{2}{c}{Censoring 34.9\%} & \multicolumn{2}{c}{Censoring 35.4\%} & \multicolumn{2}{c}{Censoring 35.0\%} \\
		\hline
		Correct & 100 & 100 & 100 & 98 & 100 & 98 & 100 & 96 \\
		FPR & 0.000 & 0.000 & 0.000 & 0.000 & 0.000 & 0.000 & 0.000 & 0.000 \\
		FNR & 0.000 & 0.000 & 0.000 & 0.000 & 0.000 & 0.002 & 0.000 & 0.000 \\
		DSM & 5.00 & 5.00 & 5.00 & 5.02 & 5.00 & 5.00 & 5.00 & 5.06 \\
		MSPE & 0.255 & 0.326 & 0.241 & 0.326 & 0.260 & 0.328 & 0.245 & 0.329 \\
		IBS & 0.063 & 0.091 & 0.053 & 0.097 & 0.063 & 0.092 & 0.053 & 0.097 \\
		\hline
		\hline
		\end{tabular}

	}
\end{table}

Table \ref{table_simulation} reports the following criteria. For each replicate the variables are selected by the 2-means rule of Section 2.5. Correct is the number of replicates, of 100, in which the selected set is exactly the set of the five data generating variables. The false positive rate, FPR, is the number of selected variables that are not in the data generating model, divided by $ p - 5 $. The false negative rate, FNR, is the number of data generating variables not selected, divided by 5. DSM, the dimension of the selected model, is the number of variables selected. MSPE is the mean squared difference between the predicted and the true log event time over the uncensored subjects of the test set, where the prediction for a subject with covariates $ x $ is the posterior median of the conditional median of the log event time, $ G^{-1}(x^{\rm T} \beta) $. IBS is the integrated Brier score defined below. We do not report an error of the coefficient estimates. In both models $ \beta $ is on the scale of the transformed time, on which the error has variance 1, but the AFT model takes $ G $ to be linear; when the data generating $ G $ is not linear, the AFT coefficients estimate those of a linear approximation rather than the data generating $ \beta $, so the two errors are not comparable.

Prediction accuracy is not straightforward to compute for survival data, and we therefore compute the squared prediction error only for the uncensored observations in the test set. Subjects whose events are observed tend to have shorter survival times than those who are censored, so the MSPE computed in this way is not an unbiased estimate of the prediction error in the whole test set, and we report it as a descriptive summary only. To include the censored observations we also use the Brier score \citep{graf1999assessment}, which is based on the predicted survival function and is
\[
\hbox{$ \text{BS}(t) = n^{-1} \sum_{i = 1}^n [{\widehat{S}(t|x_{i})^2 I(t_i^* \le t \wedge \delta_i = 1)}/{\widehat{K}(t_i^*)} + {(1 - \widehat{S}(t|x_i))^2 I(t_i^* > t)}/{\widehat{K}(t)} ] $},
\]
where the sum is over the $ n $ observations of the test set, $ \widehat{K}(\cdot) $ denotes the Kaplan--Meier estimate \citep{kaplan1958nonparametric} of the censoring distribution, based on the observations $ (t_i^*, 1 - \delta_i) $, and $ \widehat{S}(\cdot) $ is the estimated survival function. The Brier score compares the observed and the estimated survival functions and has been used to measure the goodness of fit of survival models \citep{maity2020bayesian}. It is defined at each time point $ t $ and can be integrated over a range of times to give the integrated Brier score; models with smaller scores are preferred. We evaluate $ \text{BS}(t) $ at the 15 quantiles $ \tau_1 < \cdots < \tau_{15} $ of the observed test times at probabilities $ 0.05, 0.10, \ldots, 0.75 $, with $ \widehat{S}(t|x_i) $ the posterior mean of the survival probability of test subject $ i $, and integrate it as a step function that is zero before $ \tau_1 $: $ \text{IBS} = \tau_{15}^{-1} \sum_{k = 1}^{14} \text{BS}(\tau_k) (\tau_{k + 1} - \tau_k) $. The Brier scores and the IBS are computed with the function \texttt{Score} of the \pkg{riskRegression} package \citep{gerds2025riskregression}.

mGPT selected exactly the five data generating variables in 94 to 100 of the 100 replicates in every setting, and its FPR was 0.000 to three decimals throughout. The AFT model selected them in 19 to 83 replicates with $ n = 100 $, least often for $ G(y) = y^5 + 1 $ with 35\% censoring (in 40 replicates with $ p = 200 $ and in 19 with $ p = 1000 $), and in 92 to 100 replicates with $ n = 200 $. Its errors were mainly missed signals: with $ n = 100 $ its FNR was 0.032 to 0.274 and its FPR at most 0.001. The selection by mGPT did not deteriorate as $ n $ increased from 100 to 200. With $ n = 200 $ it selected the data generating model in all 100 replicates of every setting.

mGPT also had the lower MSPE and the lower IBS in all 16 settings. Its MSPE was 0.235 to 0.341, against 0.326 to 0.490 for the AFT model, and its IBS was 0.053 to 0.083, against 0.091 to 0.133. Both methods have a smaller MSPE and IBS with 35\% than with 20\% censoring. Because the MSPE is computed over the uncensored test subjects and the IBS up to the 75\% quantile of the observed test times, both of which change with the censoring rate, the values can be compared between the methods within a setting but not across censoring rates.

These results include the fits that did not meet the convergence criterion of Section 2.5. Recomputed from the fits that met it (Supplementary Table~\ref{table_s_pass}), every comparison between the two methods above still holds; the range of Correct becomes 93.9 to 100 per 100 fits for mGPT, and 18.5 to 82.8 for the AFT model with $ n = 100 $.

\section{TCGA Glioblastoma data}  \label{section_tcga}

\subsection{Data}

Glioblastoma, also known as glioblastoma multiforme or grade IV astrocytoma, is a fast-growing, aggressive tumor of the central nervous system that forms on the supportive tissue of the brain; it is the most common grade IV brain cancer.  In 2018, more than 23,000 Americans were estimated to have been diagnosed with, and 16,000 to have died from, brain and other nervous system cancers \citep{siegel2018cancer}.  Glioblastoma accounted for 14.7\% of the primary brain and other central nervous system tumors diagnosed in the United States in 2011--2015, with a median age at diagnosis of 65 years \citep{ostrom2018cbtrus}.

We apply the method to two data sets on glioblastoma patients held at TCGA, which holds genomic, transcriptomic and proteomic data, with clinical information, for 33 types of cancer. The first data set has 48 genes and the second 17,814.

\subsection{Data with $ p = 48 $ genes}\label{arx_sec_48}

The first data set was also analyzed by \cite{kundu2018bayesian} for structural learning, with three platforms for each of 48 genes; we use the mRNA expressions only. It has 233 subjects with glioblastoma and a moderate number of predictors, $ p $ = 48. The predictors are mRNA expressions from HT-HG-U133A (Affymetrix) arrays, obtained after the quality control procedures of the TCGA Biospecimen Core, which ensure high-quality DNA and RNA extraction. The specimens are pre-processed, normalized, and annotated to the gene level. We concentrate on the genes that overlap with three critical signaling pathways, RTK/PI3K, p53, and Rb, which are involved in migration, survival and apoptosis progression of cell cycles. We took the mRNA expressions, the survival or follow-up times and the censoring indicators from the data file published with \cite{kundu2018bayesian} (their S1 Data), and standardized each gene to mean 0 and standard deviation 1 over all 233 subjects, before the data were split into training and test sets. \cite{kundu2018bayesian} imputed the censored times before fitting their model; we use them as censored observations. The times range from 3 to 3,880 days, with a median of 296 days.

\begin{figure}[h]
	\centering
	\begin{subfigure}[t]{0.32\textwidth}
		\caption{\label{figure_km}}
		\includegraphics[width=\linewidth]{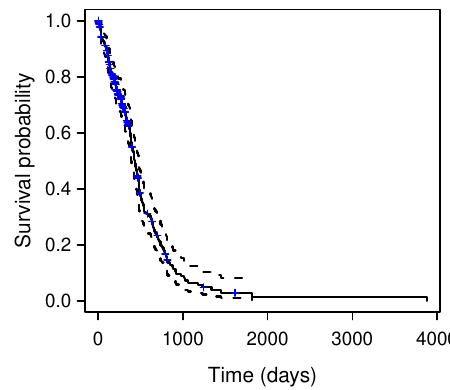}
	\end{subfigure}\hfill
	\begin{subfigure}[t]{0.32\textwidth}
		\caption{\label{figure_Ghat_Glio_48}}
		\includegraphics[width=\linewidth]{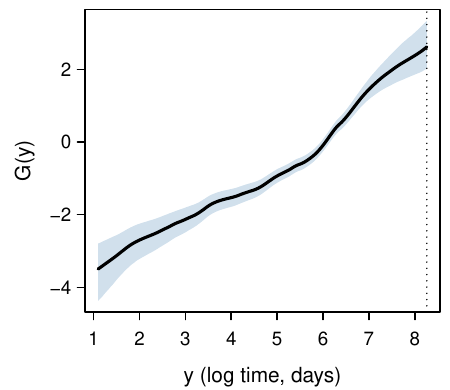}
	\end{subfigure}\hfill
	\begin{subfigure}[t]{0.32\textwidth}
		\caption{\label{figure_density_Glio_48}}
		\includegraphics[width=\linewidth]{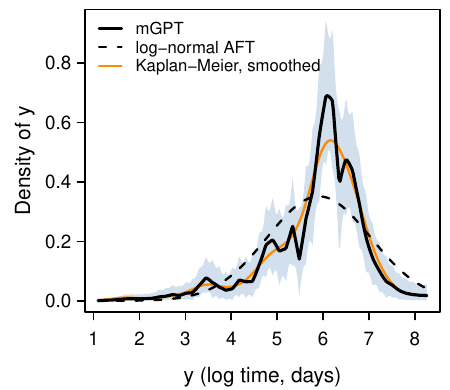}
	\end{subfigure}

	\begin{subfigure}[t]{0.32\textwidth}
		\caption{\label{figure_km_Glioblastoma_20k}}
		\includegraphics[width=\linewidth]{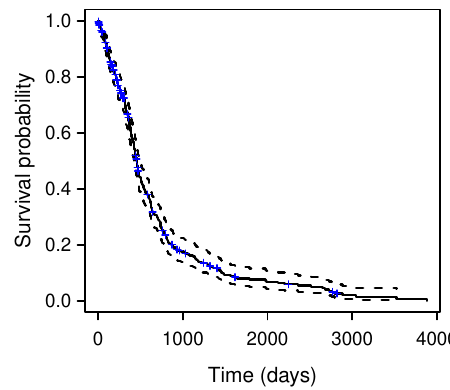}
	\end{subfigure}\hfill
	\begin{subfigure}[t]{0.32\textwidth}
		\caption{\label{figure_Ghat_Glio_20k}}
		\includegraphics[width=\linewidth]{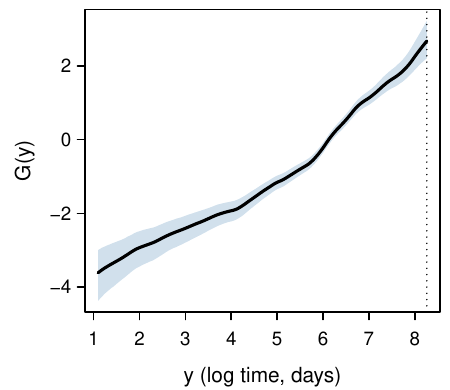}
	\end{subfigure}\hfill
	\begin{subfigure}[t]{0.32\textwidth}
		\caption{\label{figure_density_Glio_20k}}
		\includegraphics[width=\linewidth]{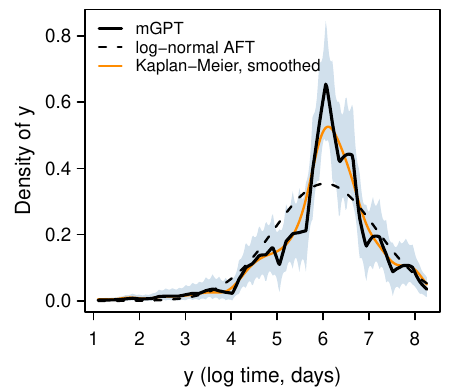}
	\end{subfigure}
	\caption{The glioblastoma data with 48 genes (top row, 233 patients) and with 17,814 genes (bottom row, 352 patients). (a, d) The Kaplan--Meier estimate of the survival function, with its 95\% confidence interval (dashed); censored times are marked in blue. (b, e) The posterior mean of the transformation $ G $ against $ y $, the log time in days, from the mGPT fit, with the pointwise 95\% credible band (shaded); the dotted line marks the log of the largest event time. (c, f) The density of $ y $ in the cohort, $ n^{-1} \sum_{i=1}^n \phi\{G(y) - x_i^{\rm T} \beta\}\, G'(y) $: the posterior mean under mGPT with its pointwise 95\% credible band, the posterior mean under the log-normal AFT model (dashed), and the Kaplan--Meier estimate of the distribution of $ y $ smoothed with a normal kernel. \label{figure_glioblastoma}}
\end{figure}

Of the 233 subjects, 70 (30\%) are censored; Figure \ref{figure_km} displays the Kaplan--Meier plot. We split the data at random into a training set with 75\% of the subjects and a test set with the remainder, keeping the proportion of censored subjects the same in both, fit the mGPT model to the training set, and use the fitted parameters to estimate the survival times of the test subjects from their mRNA expressions. This is repeated 10 times, and Table \ref{table_glioblastoma_cv} reports the results. For comparison we also report results from the Bayesian log-normal AFT model with horseshoe prior. Exponential and Weibull AFT models that include all 48 genes without shrinkage had a larger MSPE and IBS than both (Supplementary Table~\ref{table_glioblastoma_cv_ml}). The MSPE and IBS are defined as in Section \ref{section_simulation}, with the observed log times of the uncensored test subjects in place of the true ones, and C is Harrell's concordance index on the test set. The fit to the training sets is measured by the deviance information criterion (DIC; \citealp{spiegelhalter2002bayesian}) and the widely applicable information criterion (WAIC; \citealp{watanabe2010asymptotic}), which are defined in Supplementary Section~\ref{section_appendix_dic}; smaller values indicate a better fit.

\begin{table}[h]
	\caption{Prediction of the test sets and fit to the training sets for the glioblastoma data with 48 genes: mean (standard deviation) over 10 random splits of the data into a 75\% training set and a 25\% test set. MSPE: mean squared prediction error of the log time, IBS: integrated Brier score and C: concordance index, on the test set. DIC: deviance information criterion and WAIC: widely applicable information criterion, on the training set. AFT: the log-normal AFT model with the same prior. \label{table_glioblastoma_cv}}
		\centering
		\small\addtolength{\tabcolsep}{0.6pt}
		\resizebox{\textwidth}{!}{
			\begin{tabular}{lrrrrr}
				\hline
				\hline
				Method & MSPE & IBS & C & DIC & WAIC \\
				\hline
				\hline
				mGPT        & 1.553 (0.437) & 0.173 (0.014) & 0.483 (0.027) & 399.1 (15.3) & 402.3 (15.3) \\
				AFT         & 1.470 (0.424) & 0.176 (0.015) & 0.505 (0.034) & 426.7 (15.9) & 429.4 (15.1) \\
				\hline
			\end{tabular} 
		}
	
\end{table}

In Table \ref{table_glioblastoma_cv} the log-normal AFT model has the smaller MSPE, in 9 of the 10 splits, and mGPT the smaller IBS, in 8 of the 10; both differences are small relative to the variation over the splits. Neither model ranks the test subjects better than chance: the mean C is 0.483 for mGPT and 0.505 for the log-normal AFT model, although on the training sets it is 0.67 and 0.68. The Kaplan--Meier estimate from the training set, which does not use the genes, has a mean IBS of 0.171 (standard deviation 0.012) on the same test sets, against 0.173 for mGPT. In this data set the 48 expressions therefore add little to the prediction of survival, and Table \ref{table_glioblastoma_cv} compares mainly how well the models describe the distribution of the survival times.

mGPT has the smaller DIC and the smaller WAIC in each of the 10 training sets (Table \ref{table_glioblastoma_cv}), the difference in WAIC being between 12 and 45, and on the full data, where its WAIC is 535.9 against 579.4 for the log-normal AFT model and its DIC is 533.1 against 576.8. The two models have the same prior on the coefficients and differ only in the transformation, so this difference reflects the departure of the log survival times from the normal distribution.

To find the genes associated with the survival outcome, we apply the method to the full data set of 233 individuals. Figure \ref{figure_Ghat_Glio_48} displays the posterior mean of the transformation $ G $ with its pointwise 95\% credible band, and Figure \ref{figure_density_Glio_48} shows what the transformation implies for the distribution of survival times. Averaged over the patients, the density of the log time under mGPT has a sharp mode at about 440 days and a long left tail, and it follows the Kaplan--Meier estimate smoothed with a normal kernel (bandwidth 0.31, the rule of thumb of \cite{silverman1986density} applied to the log event times), which lies inside the pointwise 95\% credible band over the whole range of observed times. The log-normal AFT model cannot produce this shape: its integrated absolute difference from the smoothed Kaplan--Meier estimate is 0.37, against 0.15 for mGPT.

The 95\% credible interval of every one of the 48 coefficients contains zero, under mGPT and under the log-normal AFT model. The posterior means are small: under mGPT the largest in absolute value are 0.019 (NF1) and $ -0.018 $ (MDM2), on a scale on which the error has standard deviation 1, and the posterior probability that a coefficient has the sign of its posterior mean is at most 0.64.

The 2-means rule of Section 2.5 always selects at least one variable. Here it selects 16 genes under mGPT (Supplementary Table~\ref{table_Glioblastoma_48_genes}) and 9 genes under the log-normal AFT model, 8 of which are among the 16 (Supplementary Table~\ref{table_Gliblastoma_gene}); of the other methods of that table (BayesCox, coxnet and penAFT, described in Supplementary Section~\ref{section_appendix_additional}), BayesCox selects one gene and coxnet and penAFT none. Because no interval excludes zero and the genes do not improve the prediction of the test sets, we do not interpret these genes as associated with survival in this data set.

\subsection{Data with $ p = 17{,}814 $ genes}\label{arx_sec_17k}

The second data set is the full mRNA data publicly available from TCGA: 17,814 gene expressions together with the survival outcomes. We fit the model to all of them, without a screening step.

The data are the gene-level expressions of the tumours of the TCGA glioblastoma study \citep{cancer2008comprehensive}, measured on Agilent G4502A arrays, and the overall survival times of the patients, as provided by the R package \pkg{TCGA2STAT} \citep{wan2016tcga2stat}. We include the patients with a survival or follow-up time and no missing expression value, and standardize each gene to mean 0 and standard deviation 1 over all of these patients, before any split into training and test sets. This gives 352 patients, of whom 48 (13.6\%) are censored; the times range from 3 to 3,881 days, with a median of 424 days. Of the 352 patients, 100 were profiled on the first version of the array and 252 on the second; survival did not differ between the two groups (log-rank test, $ p = 0.95 $). Figure \ref{figure_km_Glioblastoma_20k} shows the observed Kaplan--Meier plot, and Figure \ref{figure_Ghat_Glio_20k} the posterior mean of the transformation $ G $ from the mGPT fit to all 352 patients, with its pointwise 95\% credible band. As for the data with 48 genes, the density of the log time under mGPT (Figure \ref{figure_density_Glio_20k}) has a sharp mode, at about 430 days, and a long left tail; the smoothed Kaplan--Meier estimate (bandwidth 0.24) lies inside its pointwise 95\% band throughout, and the integrated absolute difference between the two is 0.11, against 0.26 for the log-normal AFT model.

Under mGPT the 2-means rule of Section 2.5 selects one gene, RANBP17. Its coefficient has posterior mean 0.200 and 95\% credible interval $ (-0.0003, 0.501) $, and the posterior probability that it is positive, which corresponds to longer survival with higher expression, is 0.80. Under the log-normal AFT model the rule selects five genes, RANBP17 among them (Supplementary Table~\ref{table_Gliblastoma_gene}). No coefficient has a 95\% interval that excludes zero under either model. RANBP17 is also the one gene selected by BayesCox and one of the four selected by coxnet; penAFT selects 230 genes (Supplementary Table~\ref{table_Gliblastoma_gene}).

The fit of mGPT is better than that of the log-normal AFT model: on the full data its WAIC is 915.0 against 969.8, and its DIC is 909.4 against 965.7.

To assess prediction and the stability of the selection, we split the data 20 times in the same way as in Section 4.2 and fitted each method to the training set. BayesCox, coxnet and penAFT were fitted as in Supplementary Section~\ref{section_appendix_additional}. Table \ref{table_glioblastoma_20k_cv} reports the results. The five methods predict the test sets about equally well: the mean IBS is between 0.174 and 0.177 and the mean C between 0.55 and 0.57, and the differences between the methods are smaller than the standard deviations over the splits. mGPT has a smaller IBS than the log-normal AFT model in 18 of the 20 splits and a smaller MSPE in 12. Its WAIC and DIC are smaller in each of the 20 training sets, the difference in WAIC being between 19 and 55.

\begin{table}[h]
	\caption{Prediction of the test sets and number of genes selected for the glioblastoma data with 17,814 genes: mean (standard deviation) over 20 random splits of the data into a 75\% training set and a 25\% test set. MSPE, IBS and C are as in Table \ref{table_glioblastoma_cv}; the Cox models give no prediction of the time, so they have no MSPE. Genes: number of genes selected in the training set, by the 2-means rule for mGPT and the log-normal AFT model. \label{table_glioblastoma_20k_cv}}
	\centering
	\begin{tabular}{lrrrr}
		\hline
		\hline
		Method & MSPE & IBS & C & Genes \\
		\hline
		\hline
		mGPT       & 1.069 (0.263) & 0.174 (0.012) & 0.567 (0.036) & 4.1 (5.3) \\
		AFT        & 1.078 (0.251) & 0.177 (0.011) & 0.564 (0.040) & 5.5 (5.7) \\
		BayesCox   & - & 0.177 (0.012) & 0.547 (0.040) & 1.1 (0.3) \\
		coxnet     & - & 0.175 (0.009) & 0.556 (0.028) & 7.8 (3.9) \\
		penAFT     & 1.070 (0.264) & 0.176 (0.014) & 0.571 (0.031) & 79.2 (70.4) \\
		\hline
	\end{tabular}
\end{table}

The selection is not stable over the splits. RANBP17 is selected in 11 of the 20 training sets by mGPT, by the log-normal AFT model and by BayesCox, and in 17 by coxnet; under mGPT no other gene is selected in more than 7 (MCTP1 in 7, CIAPIN1 in 6), and the 95\% interval of RANBP17 excludes zero in one training set. RANBP17 is therefore the only gene for which the methods agree, and the evidence for it is weak: its interval includes zero on the full data, and it is selected in about half of the training sets. RANBP17 encodes a nuclear transport receptor of the importin-$ \beta $ family. \cite{wang2019risk} included it in a five-gene prognostic signature for glioblastoma, in which, as here, higher expression was associated with longer survival. Their signature was built from TCGA patients whose expression was measured on a different array, so it shares patients with our data and is not an independent confirmation.

As in the data with 48 genes, mGPT describes the distribution of the survival times better than the log-normal AFT model, and this does not lead to better prediction of the test sets.

\section{Discussion}  \label{section_conclusion}

We have introduced a linear transformation model for right-censored survival data, with a monotone Gaussian process prior on the transformation and a horseshoe prior on the regression coefficients. In the simulations of Section \ref{section_simulation}, in which the log event times are not normally distributed, it selected the data generating predictors more often than the log-normal AFT model with the same prior when $ n = 100 $ and at least as often when $ n = 200 $, its selection did not deteriorate as $ n $ increased, and it predicted the test data with smaller error in every setting. In the analysis of the glioblastoma data with 48 genes it had a smaller DIC and WAIC than the log-normal AFT model, but the two predicted the test sets about equally well, and no better than the Kaplan--Meier estimate. With 17,814 genes it again had the smaller DIC and WAIC and the two again predicted the test sets about equally well; one gene, RANBP17, was selected by mGPT and by all four other methods, with a 95\% credible interval that included zero.

The model has several limitations. The covariates enter linearly, so nonlinear effects and interactions are not represented. They shift the location of the response on the transformed scale only, so the model cannot represent heteroscedasticity or a conditional distribution whose shape changes with the covariates; mixture models for the conditional density, such as that of \cite{chung2009nonparametric}, are more flexible in this respect. The error on the transformed scale is normal with its scale fixed at one. The selection rule of Section 2.5 always selects at least one variable and gives no measure of the uncertainty of the selection. The MSPE is computed on uncensored test observations only. The computation is also costly, as described next.

The coefficients of the transformation are updated by elliptical slice sampling, and the computing time of this step grows with the number of knots. We used 60 knots throughout and did not study other choices.

In both glioblastoma data sets the genes carried little information about survival, and the gain from the unknown transformation was in the description of the distribution of the survival times and not in prediction or selection.

\section*{Acknowledgements}

The authors were supported by grants from the National Cancer Institute (R01-CA194391).

\section*{Code availability}

The code used in this article is available at \url{https://github.com/arnabkrmaity/gph_v1}.

\bibliographystyle{plainnat}
\bibliography{reference_density}

\clearpage
\setcounter{section}{0}\setcounter{table}{0}\setcounter{figure}{0}\setcounter{equation}{0}
\renewcommand{\thesection}{S\arabic{section}}
\renewcommand{\thetable}{S\arabic{table}}
\renewcommand{\thefigure}{S\arabic{figure}}
\renewcommand{\theequation}{S\arabic{equation}}
\makeatletter
\renewcommand{\theHsection}{S\arabic{section}}
\renewcommand{\theHtable}{S\arabic{table}}
\renewcommand{\theHfigure}{S\arabic{figure}}
\renewcommand{\theHequation}{S\arabic{equation}}
\makeatother
\begin{center}
{\LARGE Supplementary material for ``Bayesian Time-to-event Density Regression with Application to High Dimensional Data''\par}
\end{center}
\vspace{1ex}

\section{Posterior Computation}  \label{section_appendix_posterior}

This section describes the sampler that produced Table~\ref{table_simulation} of the main paper, as implemented in the \textsf{R} code that accompanies the article (function \texttt{fit\_mgpt}, with its default settings apart from the run length; see the Code availability statement of the main paper). The simulations of Sections~\ref{section_appendix_lognormal} and \ref{section_appendix_additional} of this supplement and the analyses of Section~\ref{section_tcga} of the main paper were run with the same sampler and settings.

\textit{Notation.} Write $ \bm{\theta} = (\zeta, \xi_0, \ldots, \xi_N)^{\rm T} $ for the coefficients of $ G^N $, so that $ G^N(y) = \bm{b}(y)^{\rm T} \bm{\theta} $ with $ \bm{b}(y) = (1, \kappa_0(y), \ldots, \kappa_N(y))^{\rm T} $ and $ (G^N)'(y) = \sum_{j = 0}^N \xi_j h_j(y) $. As in Section~\ref{arx_sec_gp} of the main paper, $ G^N $ is extended linearly beyond the end knots, with slopes $ \xi_0 $ below $ u_0 $ and $ \xi_N $ above $ u_N $, so that it is nondecreasing on the whole real line when all $ \xi_j \ge 0 $; under the prior every $ \xi_j $ is positive with probability one, so that $ G^N $ is strictly increasing and its inverse exists. The prior of Section 2.4 is written as $ \bm{\theta} = \sigma_K(c)\, \tilde{\bm{\theta}} $, where $ \tilde{\bm{\theta}} \sim \mbox{N}(0, \Sigma_1) $ restricted to $ \tilde\xi_j \ge 0 $ for all $ j $, $ \Sigma_1 $ is the matrix $ \Sigma^N $ computed with a kernel of unit variance, and the kernel standard deviation $ \sigma_K(c) $ is proportional to a slope scale $ c $ with $ \log c \sim \mbox{N}(\log 12, 0.6^2) $. For the horseshoe prior we write $ \eta_j = \lambda_j^{-2} $ and $ \omega = \tau^{-2} $, and $ D = \text{diag}(\eta_1^{-1}, \ldots, \eta_p^{-1}) $.

One iteration of the sampler consists of the following steps.

\textit{1. Imputation of the censored times.} Following the data augmentation strategy of \cite{tanner1987calculation}, for each censored subject we draw $ z_i $ from $ \mbox{N}(x_i^{\rm T} \bm{\beta}, 1) $ truncated to $ (G^N(y_i^*), \infty) $, by the inverse distribution function of the upper tail, and set $ y_i = (G^N)^{-1}(z_i) $, so that $ y_i > y_i^* $ with probability one; for an observed event $ y_i = y_i^* $. Given the completed data, the likelihood is the augmented-data likelihood $ \prod_{i = 1}^n \phi(G^N(y_i) - x_i^{\rm T} \bm{\beta}) \, (G^N)'(y_i) $, over all subjects. Integrating the imputed $ y_i $ of a censored subject over $ (y_i^*, \infty) $ gives its survival probability $ 1 - \Phi(G^N(y_i^*) - x_i^{\rm T} \bm{\beta}) $, so this is a data augmentation scheme for the likelihood of Section~\ref{arx_sec_model} of the main paper. Write $ \bm{z} = (G^N(y_1), \ldots, G^N(y_n))^{\rm T} $.

\textit{2. Local shrinkage parameters.} Given $ \beta_j $ and $ \omega $, the density of $ \eta_j $ is proportional to $ (1 + \eta_j)^{-1} \exp(-\eta_j \omega \beta_j^2 / 2) $. We draw $ v_j \sim U\{0, (1 + \eta_j)^{-1}\} $ and then $ \eta_j $ from the exponential distribution with rate $ \omega \beta_j^2 / 2 $ truncated to $ (0, v_j^{-1} - 1) $, by its inverse distribution function. No lower bound is placed on $ \eta_j $ or $ \omega $. \cite{johndrow2020scalable} update the local scales by rejection sampling; this slice step has the same target.

\textit{3. Updates with $ \bm{\beta} $ integrated out.} Given $ \bm{\eta} $ and $ \omega $, integrating $ \bm{\beta} $ out gives $ \bm{z} \sim \mbox{N}(0, M) $ with $ M = I_n + \omega^{-1} X D X^{\rm T} $. One eigendecomposition per iteration, of the $ n \times n $ matrix $ X D X^{\rm T} $ when $ p \ge n $ and of a $ p \times p $ matrix combined with the Woodbury identity when $ p < n $, gives $ \log |M| $ and the quadratic forms in $ M^{-1} $ for any value of $ \omega $ and $ \bm{z} $. With it, in this order:
\begin{enumerate}
	\item $ \omega $ is updated by a univariate slice step on $ \log \omega $, from the density of $ \omega $ given $ \bm{\eta} $ and $ \bm{z} $ with $ \bm{\beta} $ integrated out. This is the blocked update of the global scale of \cite{johndrow2020scalable}; they update the global scale by a random-walk Metropolis step, and we use a slice step instead.
	\item $ \tilde{\bm{\theta}} $ is updated by five steps of elliptical slice sampling \citep{murray2010elliptical} under its Gaussian prior $ \mbox{N}(0, \Sigma_1) $, with the log-likelihood $ -\frac{1}{2} \bm{z}^{\rm T} M^{-1} \bm{z} + \sum_{i = 1}^n \log (G^N)'(y_i) $, where $ \bm{z} $ depends on $ \bm{\theta} = \sigma_K(c) \tilde{\bm{\theta}} $, set to $ -\infty $ unless every $ \xi_j \ge 0 $. The constraint $ \xi_j \ge 0 $ is therefore imposed exactly: a proposal that violates it is rejected and the slice is shrunk.
	\item $ \zeta $ enters $ \bm{z} $ linearly and does not enter the derivative $ (G^N)' $, so it is drawn exactly from its Gaussian full conditional, given $ \xi_0, \ldots, \xi_N $, with $ \bm{\beta} $ integrated out.
	\item $ \log c $ is updated by two univariate slice steps, the first with $ \tilde{\bm{\theta}} $ held fixed and the second with $ \bm{\theta} $ held fixed.
	\item $ \bm{\beta} $ is drawn exactly from its full conditional $ \mbox{N}(Q^{-1} X^{\rm T} \bm{z}, Q^{-1}) $, $ Q = X^{\rm T} X + \omega\, \text{diag}(\eta_1, \ldots, \eta_p) $: when $ p \ge n $ by the algorithm of \cite{bhattacharya2016fast}, which reuses the eigendecomposition above and costs $ O(n^2 p) $, and otherwise through the Cholesky factor of $ Q $.
\end{enumerate}
Steps 2 and 3 form a partially collapsed Gibbs sampler \citep{vandyk2008partially}: $ \omega $, $ \bm{\theta} $ and $ c $ are drawn from conditionals in which $ \bm{\beta} $ is integrated out, and $ \bm{\beta} $ is drawn again before it is conditioned on, so the sampler keeps the posterior distribution invariant. With $ p $ much larger than $ n $, drawing $ \bm{\beta} $ and the transformation in turn, each given the other, mixes slowly, and integrating $ \bm{\beta} $ out removes most of this dependence.

\textit{4. Joint rescaling.} The posterior distribution is strongly correlated along the direction in which the scales of $ G^N $ and of $ \bm{\beta} $ change together, so we add a move that multiplies $ c $, $ \tau $ and $ \bm{\beta} $, and with them $ \bm{\theta} $ (with $ \tilde{\bm{\theta}} $ fixed), by a common factor $ e^{s} $. Following the generalised Gibbs sampler of \cite{liu2000generalised}, $ s $ is drawn by a slice step from the density proportional to $ \pi_c(e^{s} c)\, \pi_\tau(e^{s} \tau)\, e^{(n + 2) s} \exp\{-e^{2 s} \sum_{i = 1}^n r_i^2 / 2\} $, where $ \pi_c $ and $ \pi_\tau $ are the prior densities of $ c $ and $ \tau $ and $ r_i = G^N(y_i) - x_i^{\rm T} \bm{\beta} $ at the current values. The move keeps the posterior distribution invariant.

\textit{Comparator, starting values and output.} The log-normal AFT model of Section~\ref{section_simulation} of the main paper is the same sampler with $ G(y) = \zeta + b (y - u_0) $, $ b > 0 $, in place of $ G^N $, and the prior $ \mbox{N}(0, \text{diag}(\Sigma_{11}, \Sigma_{22})) $ truncated to $ b > 0 $ on $ (\zeta, b) $, where $ \Sigma_{11} $ and $ \Sigma_{22} $ are the prior variances of $ G(u_0) $ and $ G'(u_0) $ under the same Gaussian process. It is fitted with the option \texttt{model = "lognormal\_aft"} of \texttt{fit\_mgpt}. Each chain starts from $ \log c $ drawn from its prior, $ \tilde{\bm{\theta}} $ drawn approximately from its constrained prior, by 500 elliptical slice sampling steps without the data from a fixed point with every $ \tilde{\xi}_j > 0 $, and $ \beta_j \sim \mbox{N}(0, 4/p) $. The pointwise observed-data log-likelihood of Section~\ref{arx_sec_model} of the main paper is stored for each retained draw.

\section{Simulation on Log-Normal AFT Model}  \label{section_appendix_lognormal}

The data are generated as in Section~\ref{section_simulation} of the main paper, with $ n = 100 $ and $ 200 $ and $ p = 200 $ and $ 1000 $, except that $ G $ is the identity map, so that $ y_i \sim \mbox{N}(x_i^{\rm T} \beta, 1) $ and the log-normal AFT model is the data generating model. As in Section 3, the first five elements of $ \beta $ are $ 1 $ or $ -1 $ with random signs, the censoring times are log-normal with location chosen so that the population censoring rate is 20\%, each training set comes with an independent test set of 1,000 subjects, and each setting is replicated 100 times. mGPT and the Bayesian log-normal AFT model with the horseshoe prior are fitted with the same sampler, with the run length, starting values, selection rule and metrics of Table~\ref{table_simulation} of the main paper. The results are in Table \ref{table_simulation_from_aft}, and their Monte Carlo standard errors in Table \ref{table_s2_se}.

\begin{table}[h]
	\centering
	\caption{Simulation results when the data generating model is the log-normal AFT model ($ G $ is the identity), averaged over 100 replicates of each setting. The rows are defined as in Table~\ref{table_simulation} of the main paper: Correct, the number of replicates in which the data generating model is selected; FPR, the false positive rate; FNR, the false negative rate; DSM, the dimension of the selected model; MSPE, the mean squared error of the predicted log times of the uncensored test subjects; IBS, the integrated Brier score. Censoring: censoring rate in the training sets, averaged over the replicates. \label{table_simulation_from_aft}}
	\small
	\begin{tabular}{l|ll|ll}
	\hline\hline
	 & \multicolumn{2}{|c}{$ p = 200 $} & \multicolumn{2}{c}{$ p = 1000 $} \\
	 & mGPT & AFT & mGPT & AFT \\
	\hline\hline
	 & \multicolumn{4}{c}{$ n = 100 $} \\
	 & \multicolumn{2}{c}{Censoring 20.0\%} & \multicolumn{2}{c}{Censoring 20.1\%} \\
	\hline
	Correct & 100 & 100 & 98 & 98 \\
	FPR & 0.000 & 0.000 & 0.000 & 0.000 \\
	FNR & 0.000 & 0.000 & 0.000 & 0.000 \\
	DSM & 5.00 & 5.00 & 5.02 & 5.02 \\
	MSPE & 1.122 & 1.092 & 1.155 & 1.112 \\
	IBS & 0.094 & 0.093 & 0.095 & 0.094 \\
	\hline
	 & \multicolumn{4}{c}{$ n = 200 $} \\
	 & \multicolumn{2}{c}{Censoring 19.8\%} & \multicolumn{2}{c}{Censoring 19.5\%} \\
	\hline
	Correct & 100 & 100 & 100 & 100 \\
	FPR & 0.000 & 0.000 & 0.000 & 0.000 \\
	FNR & 0.000 & 0.000 & 0.000 & 0.000 \\
	DSM & 5.00 & 5.00 & 5.00 & 5.00 \\
	MSPE & 1.035 & 1.021 & 1.032 & 1.016 \\
	IBS & 0.090 & 0.090 & 0.090 & 0.089 \\
	\hline
	\hline
	\end{tabular}
\end{table}

All 800 fits met the convergence criterion of Section~\ref{arx_sec_inference} of the main paper, with $ \hat{R} $ at most 1.008 and bulk ESS at least 929 over all fits and all monitored quantities. When the data come from the log-normal AFT model, the two methods selected the data generating model equally often: in all 100 replicates in three of the four settings, and in 98 of 100 with $ n = 100 $ and $ p = 1000 $. The AFT model, which is the data generating model here, had a slightly smaller MSPE in every setting (for example 1.092 against 1.122 with $ n = 100 $ and $ p = 200 $), and its integrated Brier score was also smaller in every setting, by at most 0.002. The extra flexibility of mGPT therefore cost little in these settings.

\begin{figure}[h]
	\centering
	\begin{subfigure}[t]{0.45\textwidth}
		\caption{}
		\includegraphics[height = 5cm, width = 7cm]{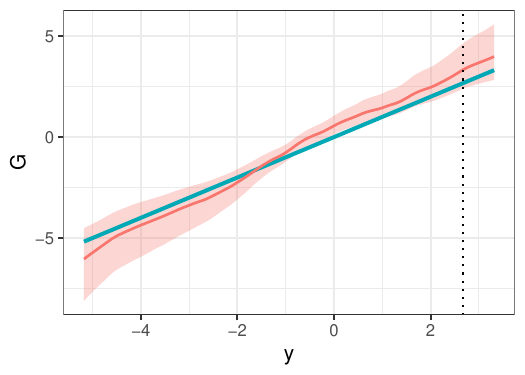}
		\label{figure_aft200}
	\end{subfigure}
	\begin{subfigure}[t]{0.45\textwidth}
		\caption{}
		\includegraphics[height = 5cm, width = 7cm]{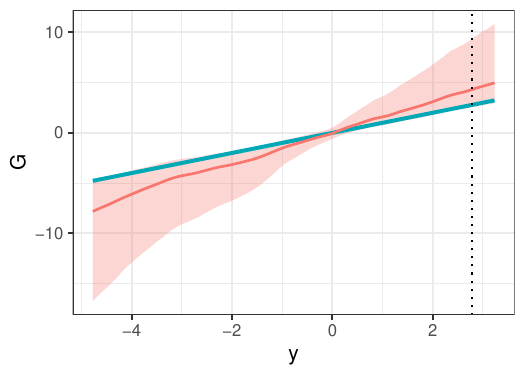}
		\label{figure_aft1000}
	\end{subfigure}
	\caption{Posterior mean (red line) and pointwise 95\% credible band (shaded) of $ G $ from the mGPT fit, and the true $ G(y) = y $ (blue-green line), when the data generating model is the log-normal AFT model; first replicate with $ n = 100 $, (a) $ p = 200 $ and (b) $ p = 1000 $. The curves are drawn over the range of the observed log times, and the dotted vertical line marks the largest observed event time.}
\end{figure}

Figures \ref{figure_aft200} and \ref{figure_aft1000} show, for the first replicate with $ n = 100 $, the posterior mean of $ G $ and its pointwise 95\% credible band against the true $ G $. With $ p = 200 $ the band misses the true $ G $ at 74 of the 400 plotted points, for $ y $ between $ -0.73 $ and $ 0.82 $; with $ p = 1000 $ it covers it at every point. Over the 100 replicates, the median proportion of the 400 points over the range of the observed log times at which the band covers the true $ G $ was 0.93 (range 0.18 to 1.00) with $ p = 200 $ and 0.63 (range 0.10 to 1.00) with $ p = 1000 $. The pointwise bands should therefore not be read as having 95\% frequentist coverage.

\begin{table}[h]
	\centering
	\caption{Monte Carlo standard errors of the entries of Table \ref{table_simulation_from_aft}. For Correct, the binomial standard error of the count; for the other rows, the standard deviation over the 100 replicates divided by 10.  \label{table_s2_se}}
	\small
	\begin{tabular}{l|ll|ll}
	\hline\hline
	 & \multicolumn{2}{|c}{$ p = 200 $} & \multicolumn{2}{c}{$ p = 1000 $} \\
	 & mGPT & AFT & mGPT & AFT \\
	\hline\hline
	 & \multicolumn{4}{c}{$ n = 100 $} \\
	 & \multicolumn{2}{c}{Censoring 20.0\%} & \multicolumn{2}{c}{Censoring 20.1\%} \\
	\hline
	Correct & 0.000 & 0.000 & 1.400 & 1.400 \\
	FPR & 0.000 & 0.000 & 0.000 & 0.000 \\
	FNR & 0.000 & 0.000 & 0.000 & 0.000 \\
	DSM & 0.000 & 0.000 & 0.014 & 0.014 \\
	MSPE & 0.010 & 0.010 & 0.012 & 0.011 \\
	IBS & 0.000 & 0.000 & 0.001 & 0.000 \\
	\hline
	 & \multicolumn{4}{c}{$ n = 200 $} \\
	 & \multicolumn{2}{c}{Censoring 19.8\%} & \multicolumn{2}{c}{Censoring 19.5\%} \\
	\hline
	Correct & 0.000 & 0.000 & 0.000 & 0.000 \\
	FPR & 0.000 & 0.000 & 0.000 & 0.000 \\
	FNR & 0.000 & 0.000 & 0.000 & 0.000 \\
	DSM & 0.000 & 0.000 & 0.000 & 0.000 \\
	MSPE & 0.008 & 0.007 & 0.007 & 0.006 \\
	IBS & 0.000 & 0.000 & 0.000 & 0.000 \\
	\hline
	\hline
	\end{tabular}
\end{table}

\section{Additional Simulations}  \label{section_appendix_additional}

We compare the proposed mGPT model with a penalized AFT model and with Bayesian and penalized Cox proportional hazards models. The Cox model leaves the baseline hazard unspecified.

\cite{johnson2012bayesian} showed that non-local priors are effective for variable selection in high-dimensional data sets, and \cite{shin2018scalable} developed a search algorithm, S5, which uses non-local priors on the regression coefficients to produce a parsimonious model. \cite{nikooienejad2020bayesian} applied the S5 algorithm to time-to-event responses under the semi-parametric Cox proportional hazards model; the procedure is implemented in the \textsf{R} package \pkg{BVSNLP} \citep{R, Nikooienejad2020BVSNLP}. We use this package to fit a Bayesian Cox proportional hazards model to the simulated data sets (referred to as BayesCox).

As a non-Bayesian Cox proportional hazards model we use the \textbf{\textit{coxnet()}}  function from the \pkg{glmnet} package \citep{simon2011regularization}, and we fit the penalized AFT model with the \pkg{penAFT} package \citep{suder2022scalable, Molstad2023penAFT}.

The data are generated as in Section~\ref{section_simulation} of the main paper with $ G(y) = y^5 + 1 $, $ n = 200 $ and $ p = 1000 $. The first two settings, with five signals and population censoring rates of 20\% and 35\%, are the corresponding settings of Table~\ref{table_simulation} of the main paper: the same simulated data sets are used, and the mGPT and AFT results are those of Table 1. The third setting has ten signals, each $ 1 $ or $ -1 $ with random signs, and a censoring rate of 25\%; mGPT and the AFT model were fitted to it in the same way. For coxnet and penAFT (lasso penalty) the tuning parameter was chosen by 5-fold cross-validation, with folds fixed for each replicate, and the selected variables are those with a nonzero coefficient at the chosen value. For BayesCox the selected variables are those of the model that \pkg{BVSNLP} returns; we used version 1.1.9 of the package, which runs under \textsf{R} 4.5 only if its default uniform prior on the model space (\texttt{mod\_prior = "unif"}) is passed explicitly, which we did. FPR and FNR are defined with $ p - k $ and $ k $ in the denominators, where $ k $ is the number of signals. The integrated Brier score is computed for all five methods as in Table 1. The MSPE is reported only for the methods that predict the log time: for penAFT the predicted log time is $ x^{\rm T} \hat{\beta} $ plus the median of the Kaplan--Meier estimate of the distribution of the training residuals. The results are in Table \ref{table_s_fivemethods}, and their Monte Carlo standard errors in Table \ref{table_s3_se}.

mGPT selected the data generating model in all 100 replicates of all three settings, the AFT model in 92, 96 and 60, and BayesCox in 60, 57 and 47. coxnet and penAFT never selected it: they kept every signal (FNR at most 0.001) but selected 32 to 57 variables on average. mGPT also had the smallest MSPE and the smallest integrated Brier score in every setting, with BayesCox close to it on the integrated Brier score (for example 0.074 against 0.073 with five signals and 20\% censoring). The convergence criterion was met by 70, 57 and 75 of the 100 mGPT fits in the three settings, the failures being almost all on $ G $, and by every AFT fit; no fit had an $ \hat{R} $ above 1.05. Recomputed from the passing fits only, Correct, FPR, FNR and DSM do not change, and the MSPE changes by at most 0.0024.

\begin{table}[h]
	\centering
	\caption{Comparison of five methods when $ G(y) = y^5 + 1 $, $ n = 200 $ and $ p = 1000 $, averaged over 100 replicates of each setting. The rows are defined as in Table \ref{table_simulation_from_aft}, with FPR and FNR computed with $ p - k $ and $ k $ in the denominators, where $ k $ is the number of signals; MSPE is not reported for the Cox models, which do not predict the log time. The first two settings are the corresponding settings of Table~\ref{table_simulation} of the main paper. Censoring: censoring rate in the training sets, averaged over the replicates. \label{table_s_fivemethods}}
	\small
	\begin{tabular}{lrrrrr}
	\hline\hline
	 & mGPT & AFT & BayesCox & coxnet & penAFT \\
	\hline\hline
	 & \multicolumn{5}{c}{Censoring 20.1\%, 5 signals (100 replicates)} \\
	\hline
	Correct & 100 & 92 & 60 & 0 & 0 \\
	FPR & 0.000 & 0.000 & 0.001 & 0.031 & 0.031 \\
	FNR & 0.000 & 0.002 & 0.000 & 0.000 & 0.000 \\
	DSM & 5.00 & 5.06 & 5.64 & 35.55 & 36.31 \\
	MSPE & 0.309 & 0.393 & -- & -- & 0.490 \\
	IBS & 0.073 & 0.116 & 0.074 & 0.083 & 0.135 \\
	\hline
	 & \multicolumn{5}{c}{Censoring 35.0\%, 5 signals (100 replicates)} \\
	\hline
	Correct & 100 & 96 & 57 & 0 & 0 \\
	FPR & 0.000 & 0.000 & 0.001 & 0.029 & 0.027 \\
	FNR & 0.000 & 0.000 & 0.000 & 0.000 & 0.000 \\
	DSM & 5.00 & 5.06 & 5.73 & 33.85 & 31.52 \\
	MSPE & 0.245 & 0.329 & -- & -- & 0.297 \\
	IBS & 0.053 & 0.097 & 0.055 & 0.061 & 0.084 \\
	\hline
	 & \multicolumn{5}{c}{Censoring 25.6\%, 10 signals (100 replicates)} \\
	\hline
	Correct & 100 & 60 & 47 & 0 & 0 \\
	FPR & 0.000 & 0.000 & 0.001 & 0.047 & 0.036 \\
	FNR & 0.000 & 0.031 & 0.000 & 0.000 & 0.001 \\
	DSM & 10.00 & 9.91 & 10.87 & 56.51 & 46.08 \\
	MSPE & 0.256 & 0.444 & -- & -- & 0.530 \\
	IBS & 0.060 & 0.109 & 0.061 & 0.074 & 0.150 \\
	\hline
	\hline
	\end{tabular}
\end{table}

\begin{table}[h]
	\centering
	\caption{Monte Carlo standard errors of the entries of Table \ref{table_s_fivemethods}, computed as in Table \ref{table_s2_se}.  \label{table_s3_se}}
	\small
	\begin{tabular}{lrrrrr}
	\hline\hline
	 & mGPT & AFT & BayesCox & coxnet & penAFT \\
	\hline\hline
	 & \multicolumn{5}{c}{Censoring 20.1\%, 5 signals (100 replicates)} \\
	\hline
	Correct & 0.000 & 2.713 & 4.899 & 0.000 & 0.000 \\
	FPR & 0.000 & 0.000 & 0.000 & 0.001 & 0.002 \\
	FNR & 0.000 & 0.002 & 0.000 & 0.000 & 0.000 \\
	DSM & 0.000 & 0.028 & 0.099 & 0.806 & 2.386 \\
	MSPE & 0.003 & 0.002 & -- & -- & 0.007 \\
	IBS & 0.001 & 0.001 & 0.001 & 0.001 & 0.002 \\
	\hline
	 & \multicolumn{5}{c}{Censoring 35.0\%, 5 signals (100 replicates)} \\
	\hline
	Correct & 0.000 & 1.960 & 4.951 & 0.000 & 0.000 \\
	FPR & 0.000 & 0.000 & 0.000 & 0.001 & 0.002 \\
	FNR & 0.000 & 0.000 & 0.000 & 0.000 & 0.000 \\
	DSM & 0.000 & 0.034 & 0.128 & 1.011 & 2.079 \\
	MSPE & 0.004 & 0.003 & -- & -- & 0.004 \\
	IBS & 0.000 & 0.001 & 0.001 & 0.001 & 0.001 \\
	\hline
	 & \multicolumn{5}{c}{Censoring 25.6\%, 10 signals (100 replicates)} \\
	\hline
	Correct & 0.000 & 4.899 & 4.991 & 0.000 & 0.000 \\
	FPR & 0.000 & 0.000 & 0.000 & 0.001 & 0.002 \\
	FNR & 0.000 & 0.006 & 0.000 & 0.000 & 0.001 \\
	DSM & 0.000 & 0.077 & 0.114 & 0.837 & 1.969 \\
	MSPE & 0.003 & 0.004 & -- & -- & 0.006 \\
	IBS & 0.000 & 0.001 & 0.001 & 0.001 & 0.001 \\
	\hline
	\hline
	\end{tabular}
\end{table}

\section{Deviance and Widely Applicable Information Criteria}  \label{section_appendix_dic}

This section defines the two criteria reported in Section~\ref{section_tcga} of the main paper; the definitions follow \cite{gelman2014understanding}.

The DIC \citep{spiegelhalter2002bayesian} combines the goodness of fit of a model with a penalty for its complexity. It is the model deviance + $2 \times$ (effective number of parameters), evaluated at a posterior point estimate of the parameter: $ \hbox{$ \text{DIC}=D(\overline{\theta})+2p_{D}, $} $ where  $ \hbox{$ D(\theta)=-2 \log f(.|\theta)$, $f(.|\theta) $} $ is the likelihood function of the  model and $\overline{\theta}$ is the posterior mean of the model parameter $\theta$. The quantity $p_{\text{D}}$, the effective number of parameters, is defined as $ \hbox{$ p_{D}=\overline{D(\theta)}-D(\overline{\theta}) $} $, where $ \hbox{$ \overline{D(\theta)} $} $ is the posterior mean of the deviance.

Because several disadvantages of the DIC have been noted (for example, see \citealt{hatfield2011joint}), we also consider the WAIC of \cite{watanabe2010asymptotic}. \cite{gelman2014understanding} noted that, unlike the DIC, the WAIC averages over the posterior distribution rather than conditioning on a point estimate. It is defined by $ \text{WAIC} = -2 (\text{lppd} - p_{\text{WAIC}}) $, where $ \text{lppd} = \sum_{i = 1}^n \log \int p(y_i|\theta) \pi(\theta|y) d \theta $ is the log pointwise predictive density, $ p(y_i|\theta) $ is the contribution of observation $ i $ to the likelihood, and the effective number of parameters $ p_{\text{WAIC}} $ is either
\[
p_{\text{WAIC}1} = 2 \sum_{i = 1}^n \left[ \log E_{\text{post}}\{p(y_i|\theta)\} - E_{\text{post}}\{\log p(y_i|\theta)\} \right]
\quad \text{or} \quad
p_{\text{WAIC}2} = \sum_{i = 1}^n \text{var}_{\text{post}}\{\log p(y_i|\theta)\},
\]
with the posterior expectations and variances replaced by averages and sample variances over the MCMC draws. The values in Sections~\ref{arx_sec_48} and \ref{arx_sec_17k} of the main paper use $ p_{\text{WAIC}2} $, with the draws of the three chains pooled; the DIC is computed from each chain and averaged over the three chains. In both, $ p(y_i|\theta) $ is the contribution of subject $ i $ to the observed-data likelihood of the log times: the density at the log time for an event, and the survival probability at the log censoring time for a censored subject.

\section{Table~\ref{table_simulation} of the main paper: Monte Carlo error, convergence and passing fits}  \label{section_appendix_table1}

This section gives the Monte Carlo standard errors of Table~\ref{table_simulation} of the main paper (Table \ref{table_s_se}), a summary of the convergence diagnostics of its fits (Table \ref{table_s_diag}), and Table 1 recomputed from the fits that met the convergence criterion of Section~\ref{arx_sec_inference} of the main paper (Table \ref{table_s_pass}). The criterion is $ \hat{R} \le 1.01 $ and bulk ESS $ \ge 400 $ \citep{vehtari2021rank}, from three chains, for every $ \beta_j $, for $ G $ at the 5\%, 25\%, 50\%, 75\% and 95\% quantiles of the observed log times, and for the total log-likelihood.

The rest of this section gives the run lengths, the convergence diagnostics and the computing times that Section~\ref{arx_sec_inference} of the main paper summarizes.

For Table~\ref{table_simulation} of the main paper, each model was fitted to each simulated data set with three chains, each started from random values (the scale of the transformation and its coefficients drawn from their prior, and $ \beta_j \sim \mbox{N}(0, 4/p) $), with 5,000 burn-in iterations followed by 50,000 iterations thinned by 10, which leaves 5,000 draws per chain. The fits to the data with 48 genes in Section~\ref{section_tcga} of the main paper used the same number of chains, starting values and run length, as did those to the 20 training sets of the data with 17,814 genes, except that the chains were thinned by 25, which leaves 2,000 draws per chain. The fits to all 352 patients of that data set had 5,000 burn-in iterations followed by 200,000 iterations thinned by 100, which also leaves 2,000 draws per chain.

Convergence was assessed with the rank-normalized split-$ \hat{R} $ and the bulk effective sample size (ESS) of \cite{vehtari2021rank}, computed from the three chains for every $ \beta_j $, for $ G $ at the 5\%, 25\%, 50\%, 75\% and 95\% quantiles of the observed log times $ y_i^* $, and for the total log-likelihood. A fit met the criterion if $ \hat{R} \le 1.01 $ and the bulk ESS was at least 400 for all of these quantities, the thresholds recommended by \cite{vehtari2021rank}. They recommend at least four chains and set the bulk ESS of 400 for that set-up, as at least 50 per split chain; with three chains the same total gives about 67 per split chain.

The criterion was met by 1,396 of the 1,600 mGPT fits (87\%) and by 1,577 of the 1,600 AFT fits (99\%). Of the 204 mGPT fits that missed it, 197 were in the four settings with $ G(y) = y^5 + 1 $ and $ n = 200 $, in which 30 to 67 of the 100 fits missed it; the 23 AFT fits that missed it were all in settings with $ n = 100 $ and $ p = 1000 $. In 209 of the 227 fits that missed the criterion a value of $ G $ was flagged; $ \beta $ was flagged in 23 and the log-likelihood in 33 (a fit can be flagged on more than one). No fit had an $ \hat{R} $ above 1.05: the largest values were 1.044 for $ G $, 1.026 for $ \beta $ and 1.016 for the log-likelihood, and the smallest bulk ESS was 53, for $ G $. Table~\ref{table_simulation} of the main paper uses all fits. Recomputed from the fits that met the criterion (Table \ref{table_s_pass}), each setting keeping at least 33 of its 100 fits, its entries change by at most 0.74 in Correct (per 100 fits), 0.006 in FNR, 0.07 in DSM, 0.006 in MSPE and 0.0008 in IBS. In the four settings with $ G(y) = y^5 + 1 $ and $ n = 200 $, the mGPT fits that missed the criterion selected the data generating model in every replicate, as did those that met it, and their mean MSPE and IBS differed from those of the passing fits by less than 0.01, but their mean absolute error in the estimate of $ G $ over the range of the observed log times was larger.

For the data with 48 genes the same criterion was met by both models on the full data and in each of the 10 training sets of Section~\ref{section_tcga} of the main paper; over these fits the largest $ \hat{R} $ was 1.005 and the smallest bulk ESS was 1,832. For the data with 17,814 genes, neither model met the criterion on the full data with 50,000 iterations: three coefficients were flagged under each. These two fits were therefore run for 200,000 iterations, and both then met it, with a largest $ \hat{R} $ of 1.005 and a smallest bulk ESS of 506. The fits to the 20 training sets, with 50,000 iterations, met the criterion in 5 cases for mGPT and in 7 for the AFT model. In each of the others between one and three of the 17,814 coefficients were flagged, and the log-likelihood in 4 mGPT fits and 2 AFT fits; $ G $ was flagged in none. Over the training-set fits the largest $ \hat{R} $ was 1.051 and the smallest bulk ESS was 64, both for a coefficient.

For Table~\ref{table_simulation} of the main paper, the median elapsed time per chain of 55,000 iterations, with each chain on one core of an Intel Xeon CPU Max 9462 processor, was 4.2 minutes for mGPT with $ n = 100 $ and $ p = 200 $, 5.3 minutes with $ n = 100 $ and $ p = 1000 $, 8.9 minutes with $ n = 200 $ and $ p = 200 $, and 12.1 minutes with $ n = 200 $ and $ p = 1000 $; for the AFT model the times were 3.0, 4.2, 8.2 and 11.0 minutes. The chains were run in parallel on a computing cluster.

\begin{table}[h]
	\centering
	\caption{Monte Carlo standard errors of the entries of Table~\ref{table_simulation} of the main paper, over the 100 replicates of each setting. For Correct, the binomial standard error of the count, $ \{100\, \hat{q} (1 - \hat{q})\}^{1/2} $, where $ \hat{q} $ is the proportion of replicates in which the data generating model was selected; for the other rows, the standard deviation over the replicates divided by 10. Censoring: censoring rate in the training sets, averaged over the replicates.  \label{table_s_se}}
	\resizebox{\textwidth}{!}{
		\begin{tabular}{l|ll|ll|ll|ll}
		\hline\hline
		 & \multicolumn{4}{|c}{$ p = 200 $} & \multicolumn{4}{c}{$ p = 1000 $} \\
		 & \multicolumn{2}{c}{$ G(y) = y^3 + 1 $} & \multicolumn{2}{c}{$ G(y) = y^5 + 1 $} & \multicolumn{2}{c}{$ G(y) = y^3 + 1 $} & \multicolumn{2}{c}{$ G(y) = y^5 + 1 $} \\
		 & mGPT & AFT & mGPT & AFT & mGPT & AFT & mGPT & AFT \\
		\hline\hline
		 & \multicolumn{8}{c}{$ n = 100 $} \\
		 & \multicolumn{2}{c}{Censoring 20.3\%} & \multicolumn{2}{c}{Censoring 20.9\%} & \multicolumn{2}{c}{Censoring 19.6\%} & \multicolumn{2}{c}{Censoring 19.9\%} \\
		\hline
		Correct & 1.400 & 4.073 & 0.000 & 4.854 & 0.995 & 3.756 & 1.400 & 4.984 \\
		FPR & 0.000 & 0.000 & 0.000 & 0.000 & 0.000 & 0.000 & 0.000 & 0.000 \\
		FNR & 0.002 & 0.009 & 0.000 & 0.011 & 0.000 & 0.008 & 0.004 & 0.018 \\
		DSM & 0.014 & 0.057 & 0.000 & 0.076 & 0.010 & 0.046 & 0.022 & 0.116 \\
		MSPE & 0.005 & 0.007 & 0.004 & 0.006 & 0.003 & 0.006 & 0.004 & 0.009 \\
		IBS & 0.001 & 0.001 & 0.001 & 0.001 & 0.000 & 0.001 & 0.001 & 0.002 \\
		\hline
		 & \multicolumn{2}{c}{Censoring 34.2\%} & \multicolumn{2}{c}{Censoring 35.5\%} & \multicolumn{2}{c}{Censoring 35.4\%} & \multicolumn{2}{c}{Censoring 34.8\%} \\
		\hline
		Correct & 0.000 & 4.583 & 0.995 & 4.899 & 2.375 & 4.828 & 1.706 & 3.923 \\
		FPR & 0.000 & 0.000 & 0.000 & 0.000 & 0.000 & 0.000 & 0.000 & 0.000 \\
		FNR & 0.000 & 0.011 & 0.000 & 0.018 & 0.004 & 0.015 & 0.007 & 0.023 \\
		DSM & 0.000 & 0.066 & 0.010 & 0.101 & 0.068 & 0.205 & 0.033 & 0.135 \\
		MSPE & 0.006 & 0.007 & 0.004 & 0.007 & 0.006 & 0.010 & 0.005 & 0.010 \\
		IBS & 0.000 & 0.001 & 0.001 & 0.001 & 0.001 & 0.002 & 0.001 & 0.002 \\
		\hline
		 & \multicolumn{8}{c}{$ n = 200 $} \\
		 & \multicolumn{2}{c}{Censoring 19.8\%} & \multicolumn{2}{c}{Censoring 19.6\%} & \multicolumn{2}{c}{Censoring 20.3\%} & \multicolumn{2}{c}{Censoring 20.1\%} \\
		\hline
		Correct & 0.000 & 0.000 & 0.000 & 0.000 & 0.000 & 0.000 & 0.000 & 2.713 \\
		FPR & 0.000 & 0.000 & 0.000 & 0.000 & 0.000 & 0.000 & 0.000 & 0.000 \\
		FNR & 0.000 & 0.000 & 0.000 & 0.000 & 0.000 & 0.000 & 0.000 & 0.002 \\
		DSM & 0.000 & 0.000 & 0.000 & 0.000 & 0.000 & 0.000 & 0.000 & 0.028 \\
		MSPE & 0.004 & 0.003 & 0.004 & 0.003 & 0.003 & 0.003 & 0.003 & 0.002 \\
		IBS & 0.000 & 0.001 & 0.000 & 0.001 & 0.000 & 0.001 & 0.001 & 0.001 \\
		\hline
		 & \multicolumn{2}{c}{Censoring 34.5\%} & \multicolumn{2}{c}{Censoring 34.9\%} & \multicolumn{2}{c}{Censoring 35.4\%} & \multicolumn{2}{c}{Censoring 35.0\%} \\
		\hline
		Correct & 0.000 & 0.000 & 0.000 & 1.400 & 0.000 & 1.400 & 0.000 & 1.960 \\
		FPR & 0.000 & 0.000 & 0.000 & 0.000 & 0.000 & 0.000 & 0.000 & 0.000 \\
		FNR & 0.000 & 0.000 & 0.000 & 0.000 & 0.000 & 0.002 & 0.000 & 0.000 \\
		DSM & 0.000 & 0.000 & 0.000 & 0.014 & 0.000 & 0.014 & 0.000 & 0.034 \\
		MSPE & 0.004 & 0.004 & 0.004 & 0.003 & 0.004 & 0.004 & 0.004 & 0.003 \\
		IBS & 0.000 & 0.001 & 0.000 & 0.001 & 0.000 & 0.001 & 0.000 & 0.001 \\
		\hline
		\hline
		\end{tabular}

	}
\end{table}

\begin{table}[h]
	\centering
	\caption{Convergence of the fits of Table~\ref{table_simulation} of the main paper, by setting and method, 100 fits each. Pass: percentage of fits that met the convergence criterion. $ \hat{R}_\beta $ max: largest $ \hat{R} $ over all $ \beta_j $ and all fits. ESS$ _\beta $ med: median over the fits of the smallest bulk ESS over the $ \beta_j $. $ \hat{R}_G $ max and ESS$ _G $ med: the same for $ G $ at the five quantiles. ESS$ _\ell $ med: median over the fits of the bulk ESS of the total log-likelihood. CPU min: median over the fits of the elapsed time of the three chains together, in minutes, each chain on one core of an Intel Xeon CPU Max 9462 processor. The bulk ESS of $ \beta $ is computed from every fifth retained draw, 1,000 per chain; that of $ G $ and of the log-likelihood from all 5,000 retained draws per chain.   \label{table_s_diag}}
	\resizebox{\textwidth}{!}{
		\begin{tabular}{rlrrlrrrrrrrr}
		\hline
		$p$ & $G$ & $n$ & cens. & method & fits & pass & $\hat R_\beta$ max & ESS$_\beta$ med & $\hat R_G$ max & ESS$_G$ med & ESS$_{\ell}$ med & CPU min \\
		\hline
		 200 & $y^3$ & 100 & 0.20 & AFT & 100 & 100\% & 1.005 & 2381 & 1.002 & 7960 & 6278 & 9.0 \\
		 200 & $y^3$ & 100 & 0.20 & mGPT & 100 & 100\% & 1.005 & 2316 & 1.005 & 2525 & 3193 & 12.2 \\
		 200 & $y^3$ & 100 & 0.35 & AFT & 100 & 100\% & 1.005 & 2343 & 1.002 & 6285 & 5195 & 9.1 \\
		 200 & $y^3$ & 100 & 0.35 & mGPT & 100 & 100\% & 1.006 & 2328 & 1.005 & 2735 & 3449 & 12.9 \\
		 200 & $y^3$ & 200 & 0.20 & AFT & 100 & 100\% & 1.004 & 2404 & 1.001 & 12115 & 9136 & 24.4 \\
		 200 & $y^3$ & 200 & 0.20 & mGPT & 100 & 100\% & 1.005 & 2371 & 1.009 & 1371 & 1783 & 26.3 \\
		 200 & $y^3$ & 200 & 0.35 & AFT & 100 & 100\% & 1.005 & 2425 & 1.001 & 11157 & 8209 & 24.7 \\
		 200 & $y^3$ & 200 & 0.35 & mGPT & 100 & 99\% & 1.005 & 2361 & 1.007 & 1629 & 2268 & 27.5 \\
		 200 & $y^5$ & 100 & 0.20 & AFT & 100 & 100\% & 1.006 & 2376 & 1.003 & 7110 & 5665 & 8.9 \\
		 200 & $y^5$ & 100 & 0.20 & mGPT & 100 & 100\% & 1.004 & 2172 & 1.008 & 1189 & 2160 & 12.3 \\
		 200 & $y^5$ & 100 & 0.35 & AFT & 100 & 100\% & 1.005 & 2325 & 1.002 & 5462 & 4301 & 9.1 \\
		 200 & $y^5$ & 100 & 0.35 & mGPT & 100 & 98\% & 1.006 & 2228 & 1.018 & 1381 & 2643 & 12.9 \\
		 200 & $y^5$ & 200 & 0.20 & AFT & 100 & 100\% & 1.004 & 2415 & 1.001 & 12496 & 9058 & 24.3 \\
		 200 & $y^5$ & 200 & 0.20 & mGPT & 100 & 43\% & 1.008 & 2310 & 1.031 & 454 & 835 & 26.1 \\
		 200 & $y^5$ & 200 & 0.35 & AFT & 100 & 100\% & 1.005 & 2411 & 1.001 & 11881 & 8867 & 24.8 \\
		 200 & $y^5$ & 200 & 0.35 & mGPT & 100 & 33\% & 1.006 & 2332 & 1.044 & 306 & 1149 & 27.5 \\
		1000 & $y^3$ & 100 & 0.20 & AFT & 100 & 99\% & 1.009 & 1385 & 1.010 & 1908 & 1814 & 12.6 \\
		1000 & $y^3$ & 100 & 0.20 & mGPT & 100 & 100\% & 1.007 & 1479 & 1.006 & 1822 & 1973 & 15.6 \\
		1000 & $y^3$ & 100 & 0.35 & AFT & 100 & 91\% & 1.012 & 1107 & 1.013 & 1623 & 1608 & 12.6 \\
		1000 & $y^3$ & 100 & 0.35 & mGPT & 100 & 98\% & 1.014 & 1305 & 1.013 & 1869 & 2028 & 16.2 \\
		1000 & $y^3$ & 200 & 0.20 & AFT & 100 & 100\% & 1.006 & 2085 & 1.002 & 5003 & 3704 & 33.2 \\
		1000 & $y^3$ & 200 & 0.20 & mGPT & 100 & 99\% & 1.006 & 1940 & 1.011 & 1545 & 2345 & 36.2 \\
		1000 & $y^3$ & 200 & 0.35 & AFT & 100 & 100\% & 1.007 & 2014 & 1.008 & 4397 & 3298 & 33.2 \\
		1000 & $y^3$ & 200 & 0.35 & mGPT & 100 & 100\% & 1.006 & 1771 & 1.006 & 1557 & 2213 & 37.6 \\
		1000 & $y^5$ & 100 & 0.20 & AFT & 100 & 95\% & 1.026 & 1126 & 1.015 & 1418 & 1308 & 12.4 \\
		1000 & $y^5$ & 100 & 0.20 & mGPT & 100 & 100\% & 1.007 & 1335 & 1.008 & 1322 & 1845 & 15.6 \\
		1000 & $y^5$ & 100 & 0.35 & AFT & 100 & 92\% & 1.013 & 888 & 1.011 & 1199 & 1051 & 12.6 \\
		1000 & $y^5$ & 100 & 0.35 & mGPT & 100 & 99\% & 1.007 & 1367 & 1.008 & 1449 & 1945 & 16.1 \\
		1000 & $y^5$ & 200 & 0.20 & AFT & 100 & 100\% & 1.006 & 2144 & 1.007 & 5305 & 3919 & 32.8 \\
		1000 & $y^5$ & 200 & 0.20 & mGPT & 100 & 70\% & 1.008 & 1861 & 1.040 & 564 & 1738 & 35.2 \\
		1000 & $y^5$ & 200 & 0.35 & AFT & 100 & 100\% & 1.006 & 2011 & 1.003 & 4428 & 3335 & 33.2 \\
		1000 & $y^5$ & 200 & 0.35 & mGPT & 100 & 57\% & 1.008 & 1786 & 1.029 & 502 & 1808 & 36.4 \\
		\hline
		\end{tabular}
	}
\end{table}

\begin{table}[h]
	\centering
	\caption{Table~\ref{table_simulation} of the main paper recomputed from the fits that met the convergence criterion. Correct is the number of replicates, per 100 passing fits, in which the data generating model was selected. The number of passing fits per setting and method is given in Table \ref{table_s_diag} (at least 33). Censoring: censoring rate in the training sets, averaged over all 100 replicates.   \label{table_s_pass}}
	\resizebox{\textwidth}{!}{
		\begin{tabular}{l|ll|ll|ll|ll}
		\hline\hline
		 & \multicolumn{4}{|c}{$ p = 200 $} & \multicolumn{4}{c}{$ p = 1000 $} \\
		 & \multicolumn{2}{c}{$ G(y) = y^3 + 1 $} & \multicolumn{2}{c}{$ G(y) = y^5 + 1 $} & \multicolumn{2}{c}{$ G(y) = y^3 + 1 $} & \multicolumn{2}{c}{$ G(y) = y^5 + 1 $} \\
		 & mGPT & AFT & mGPT & AFT & mGPT & AFT & mGPT & AFT \\
		\hline\hline
		 & \multicolumn{8}{c}{$ n = 100 $} \\
		 & \multicolumn{2}{c}{Censoring 20.3\%} & \multicolumn{2}{c}{Censoring 20.9\%} & \multicolumn{2}{c}{Censoring 19.6\%} & \multicolumn{2}{c}{Censoring 19.9\%} \\
		\hline
		Correct & 98.0 & 79.0 & 100.0 & 62.0 & 99.0 & 82.8 & 98.0 & 45.3 \\
		FPR & 0.000 & 0.001 & 0.000 & 0.001 & 0.000 & 0.000 & 0.000 & 0.000 \\
		FNR & 0.002 & 0.034 & 0.000 & 0.068 & 0.000 & 0.032 & 0.006 & 0.149 \\
		DSM & 5.00 & 4.93 & 5.00 & 4.81 & 5.01 & 4.92 & 4.97 & 4.64 \\
		MSPE & 0.341 & 0.451 & 0.321 & 0.459 & 0.320 & 0.432 & 0.310 & 0.489 \\
		IBS & 0.083 & 0.114 & 0.080 & 0.127 & 0.080 & 0.110 & 0.078 & 0.132 \\
		\hline
		 & \multicolumn{2}{c}{Censoring 34.2\%} & \multicolumn{2}{c}{Censoring 35.5\%} & \multicolumn{2}{c}{Censoring 35.4\%} & \multicolumn{2}{c}{Censoring 34.8\%} \\
		\hline
		Correct & 100.0 & 70.0 & 99.0 & 40.0 & 93.9 & 63.7 & 97.0 & 18.5 \\
		FPR & 0.000 & 0.000 & 0.000 & 0.001 & 0.000 & 0.000 & 0.000 & 0.000 \\
		FNR & 0.000 & 0.054 & 0.000 & 0.152 & 0.006 & 0.088 & 0.010 & 0.272 \\
		DSM & 5.00 & 4.81 & 5.01 & 4.47 & 5.08 & 4.91 & 4.95 & 4.01 \\
		MSPE & 0.264 & 0.365 & 0.243 & 0.391 & 0.274 & 0.400 & 0.235 & 0.435 \\
		IBS & 0.068 & 0.097 & 0.059 & 0.108 & 0.069 & 0.102 & 0.059 & 0.116 \\
		\hline
		 & \multicolumn{8}{c}{$ n = 200 $} \\
		 & \multicolumn{2}{c}{Censoring 19.8\%} & \multicolumn{2}{c}{Censoring 19.6\%} & \multicolumn{2}{c}{Censoring 20.3\%} & \multicolumn{2}{c}{Censoring 20.1\%} \\
		\hline
		Correct & 100.0 & 100.0 & 100.0 & 100.0 & 100.0 & 100.0 & 100.0 & 92.0 \\
		FPR & 0.000 & 0.000 & 0.000 & 0.000 & 0.000 & 0.000 & 0.000 & 0.000 \\
		FNR & 0.000 & 0.000 & 0.000 & 0.000 & 0.000 & 0.000 & 0.000 & 0.002 \\
		DSM & 5.00 & 5.00 & 5.00 & 5.00 & 5.00 & 5.00 & 5.00 & 5.06 \\
		MSPE & 0.316 & 0.389 & 0.298 & 0.391 & 0.325 & 0.398 & 0.306 & 0.393 \\
		IBS & 0.076 & 0.102 & 0.072 & 0.115 & 0.078 & 0.104 & 0.073 & 0.116 \\
		\hline
		 & \multicolumn{2}{c}{Censoring 34.5\%} & \multicolumn{2}{c}{Censoring 34.9\%} & \multicolumn{2}{c}{Censoring 35.4\%} & \multicolumn{2}{c}{Censoring 35.0\%} \\
		\hline
		Correct & 100.0 & 100.0 & 100.0 & 98.0 & 100.0 & 98.0 & 100.0 & 96.0 \\
		FPR & 0.000 & 0.000 & 0.000 & 0.000 & 0.000 & 0.000 & 0.000 & 0.000 \\
		FNR & 0.000 & 0.000 & 0.000 & 0.000 & 0.000 & 0.002 & 0.000 & 0.000 \\
		DSM & 5.00 & 5.00 & 5.00 & 5.02 & 5.00 & 5.00 & 5.00 & 5.06 \\
		MSPE & 0.255 & 0.326 & 0.236 & 0.326 & 0.260 & 0.328 & 0.243 & 0.329 \\
		IBS & 0.063 & 0.091 & 0.053 & 0.097 & 0.063 & 0.092 & 0.053 & 0.097 \\
		\hline
		\hline
		\end{tabular}

	}
\end{table}

\section{Additional Results for the Glioblastoma Data}  \label{section_appendix_glioblastoma}

Table \ref{table_Gliblastoma_gene} lists the genes selected by each of the methods considered in the article. 

\begin{table}
    \centering
    \caption{Selected Genes in Glioblastoma Data by different models. For both data sets, mGPT and AFT (the log-normal AFT model) are the genes selected by the 2-means rule from the fits to the full data of Sections~\ref{arx_sec_48} and \ref{arx_sec_17k} of the main paper; under neither model does the 95\% credible interval of any coefficient exclude zero. BayesCox is the highest-posterior model of BVSNLP, and coxnet and penAFT are the nonzero coefficients at the penalty chosen by 5-fold cross-validation. \label{table_Gliblastoma_gene}}
    \begin{tabular}{l|l}
    \hline
    \hline
    Model & Discovered Genes  \\
    \hline
    \multicolumn{2}{c}{Data with 48 genes}  \\
    \hline
       mGPT & AKT1, AKT2, CDKN2B, EGFR, FGFR1, HRAS, IGF1R, MDM2, \\
       & NF1, NRAS, PIK3CB, PIK3CD, PIK3R2, RAF1, RB1, SRC \\
       AFT & HRAS, MDM2, NF1, PIK3CB, PIK3CD, RAF1, RB1, SRC, TP53 \\
       BayesCox & FGFR1 \\
       coxnet & No gene selected \\
       penAFT & No gene selected \\
       \hline
       \multicolumn{2}{c}{Data with 17,814 genes}  \\
    \hline
       mGPT & RANBP17  \\
       AFT & CIAPIN1, MCTP1, RANBP17, RPL13, THAP1  \\
       BayesCox & RANBP17 \\
       coxnet & CIAPIN1, DYNLT3, RANBP17, SNX10 \\
       penAFT & 230 genes selected \\
       \hline
       \hline
    \end{tabular}
\end{table}

Table \ref{table_Glioblastoma_48_genes} gives the coefficients of the 16 genes selected by the 2-means rule from the mGPT fit to the data with 48 genes, and Table \ref{table_glioblastoma_cv_ml} the prediction of the test sets of that data set by Exponential and Weibull AFT models.

For the data with 48 genes, the posterior mean of the transformation $ G $ ranges from $ -3.49 $ to $ 2.62 $ over the observed log times, and its pointwise 95\% credible band is at most 1.58 wide; the density of the log time in the cohort has a mode of height 0.69 under mGPT, 0.35 under the log-normal AFT model and 0.54 for the smoothed Kaplan--Meier estimate. For the data with 17,814 genes the posterior mean of $ G $ ranges from $ -3.61 $ to $ 2.67 $ and the band is at most 1.38 wide; the density has a mode of height 0.65 under mGPT and 0.35 under the log-normal AFT model. In that data set the 2-means rule selects five genes under the log-normal AFT model, RANBP17, RPL13, MCTP1, CIAPIN1 and THAP1 (Table \ref{table_Gliblastoma_gene}); the coefficient of RANBP17 has posterior mean 0.077 and 95\% credible interval $ (-0.0005, 0.424) $.

\begin{table}[h!]
	\centering
	\caption{Genes selected by the 2-means rule from the mGPT fit to the glioblastoma data with 48 genes (Section~\ref{arx_sec_48} of the main paper): posterior mean and 95\% credible interval of the coefficient, and the posterior probability that the coefficient has the sign of its posterior mean. A positive coefficient corresponds to longer survival. The gene symbols are those of the data file. \label{table_Glioblastoma_48_genes}}
	\begin{tabular}{lrcr}
		\hline
		\hline
		Gene & Posterior mean & 95\% interval & Probability of sign \\
		\hline
		\hline
		AKT1    & $-$0.009 & ($-$0.117, 0.021) & 0.58 \\
		AKT2    & 0.007 & ($-$0.020, 0.087) & 0.57 \\
		CDKN2B  & 0.007 & ($-$0.020, 0.091) & 0.57 \\
		EGFR    & $-$0.007 & ($-$0.096, 0.020) & 0.57 \\
		FGFR1   & $-$0.008 & ($-$0.102, 0.022) & 0.58 \\
		HRAS    & $-$0.012 & ($-$0.138, 0.017) & 0.60 \\
		IGF1R   & $-$0.007 & ($-$0.095, 0.021) & 0.57 \\
		MDM2    & $-$0.018 & ($-$0.157, 0.014) & 0.64 \\
		NF1     & 0.019 & ($-$0.017, 0.207) & 0.61 \\
		NRAS    & 0.007 & ($-$0.021, 0.089) & 0.57 \\
		PIK3CB  & $-$0.010 & ($-$0.120, 0.020) & 0.58 \\
		PIK3CD  & 0.010 & ($-$0.019, 0.123) & 0.58 \\
		PIK3R2  & 0.007 & ($-$0.021, 0.090) & 0.56 \\
		RAF1    & $-$0.014 & ($-$0.162, 0.019) & 0.59 \\
		RB1     & 0.008 & ($-$0.021, 0.096) & 0.57 \\
		SRC     & 0.009 & ($-$0.019, 0.114) & 0.58 \\
		\hline
		\hline
	\end{tabular}
\end{table}

\begin{table}[h!]
	\caption{Prediction of the test sets for the glioblastoma data with 48 genes by Exponential and Weibull AFT models, fitted by maximum likelihood with all 48 genes and no shrinkage: mean (standard deviation) over the 10 random splits of Table~\ref{table_glioblastoma_cv} of the main paper. MSPE, IBS and C are as in that table. The DIC and WAIC are not defined for these models. \label{table_glioblastoma_cv_ml}}
	\centering
	\begin{tabular}{lrrr}
		\hline
		\hline
		Method & MSPE & IBS & C \\
		\hline
		\hline
		Exponential & 1.953 (0.380) & 0.211 (0.018) & 0.535 (0.026) \\
		Weibull     & 1.929 (0.422) & 0.224 (0.023) & 0.526 (0.033) \\
		\hline
	\end{tabular}
\end{table}

\end{document}